\documentclass[aps,pra,reprint,superscriptaddress,amsmath,amssymb]{revtex4-2}
\usepackage[T1]{fontenc}
\usepackage{graphicx}
\usepackage{bm}
\usepackage{amsfonts}
\usepackage{braket}
\usepackage{booktabs}
\usepackage{dcolumn}
\usepackage{xcolor}
\usepackage{hyperref}
\hypersetup{
  colorlinks=true,
  linkcolor=blue,
  citecolor=blue,
  urlcolor=blue
}
\newcommand{\up}{\uparrow}
\newcommand{\down}{\downarrow}
\newcommand{\Tr}{\operatorname{Tr}}
\newcommand{\ha}[1]{\langle #1\rangle_{\mathrm{Haar}}}
\newcommand{\haB}[1]{\left\langle #1\right\rangle_{\mathrm{Haar}}}
\newcommand{\HH}{\mathrm{H}}

\begin{document}
\flushbottom

\title{Enhancing ballistic spreading and coin-position entanglement \\ in quantum walks with symmetric phase defects}

\author{Patrick J. de L. Barbosa}
\affiliation{Departamento de F\'isica, Universidade do Estado de Santa Catarina, 89219-710, Joinville, SC, Brazil}

\author{Rafael Vieira}
\affiliation{Departamento de F\'isica, Universidade do Estado de Santa Catarina, 89219-710, Joinville, SC, Brazil}

\author{Edgard P. M. Amorim}
\email{edgard.amorim@udesc.br} 
\affiliation{Departamento de F\'isica, Universidade do Estado de Santa Catarina, 89219-710, Joinville, SC, Brazil}

\date{\today}

\begin{abstract}

Spatial inhomogeneities in quantum walks can induce localization and suppress spreading and coin-position entanglement. Here we show that two identical static phase defects, placed symmetrically about the origin of a one-dimensional Hadamard walk, can instead enhance both quantities. An exact position-dependent unitary transformation establishes that global- and relative-phase defects produce identical position probability distributions, although their coin-position entanglement need not coincide. Within the sampled distance--phase grid, Haar averaging over the initial coin states reveals maximum mean gains of approximately $62\%$ in ballistic spreading and $13\%$ in entanglement. At a suitable defect phase, more than $74\%$ of the sampled initial states exhibit simultaneous gains exceeding $5\%$ in both observables. For defects at $j=\pm2$ with phase $\theta=\pi$, an exact spectral solution establishes asymptotic ballistic enhancement for every pure initial coin state, with gains ranging from approximately $23\%$ to $196\%$. Spectral evaluation at the phase maximizing the mean entanglement gain indicates the same property. Despite partial localization, the enhancement originates from the redistribution of propagating spectral weight toward large submaximal velocities and the suppression of the drift. An analytical Airy scaling analysis further reveals that enhanced spreading can coexist with suppressed ballistic-front intensities. These results demonstrate how symmetric phase defects enable deterministic control of spreading and coin-position entanglement without modifying the homogeneous bulk dispersion.

\end{abstract}


\maketitle

\section{Introduction}\label{sec:intro}

Quantum walks are the coherent counterparts of classical random walks, in which interference between alternative paths replaces the probabilistic addition of mutually exclusive trajectories. In the discrete-time formulation, a coin operation acting on an internal degree of freedom is followed by a conditional displacement on a lattice, giving rise to a unitary dynamics that couples the internal and spatial degrees of freedom \cite{aharonov,kempe,andraca}. 

On a homogeneous line, a suitably initialized quantum walker spreads ballistically, with a variance proportional to the square of the number of steps, rather than the linear growth characteristic of an unbiased classical random walk \cite{nayak,ambainis,konnoLimit}. This difference underlies applications to quantum search algorithms \cite{shenvi,tulsi} and universal quantum computation \cite{childs,lovett}, while quantum-walk models also provide a framework for investigating coherent energy transport in biological systems \cite{mohseni}. Experimental implementations range from neutral atoms in optical lattices and trapped ions to photonic networks and integrated optical devices \cite{karski,zahringer,schreiber2010,crespi,wangbook}. Such platforms allow controlled changes of the local coin and thus enable the investigation of transport in engineered spatial environments.

Two complementary quantities characterize the dynamics of a coined quantum walk. The spatial variance measures the extent of propagation, whereas the entropy of the reduced coin state quantifies the entanglement between the coin and the position for a pure walker state. Both depend on interference, the coin operation and the initial state. In translationally invariant walks, the dependence of the asymptotic entanglement on the initial coin and spatial profiles can be investigated in momentum space \cite{abal,orthey2017,orthey2019}. Inhomogeneous coins, on the other hand, introduce scattering and may substantially modify the transport and entanglement properties. In particular, spatially quenched disorder can lead to Anderson-like localization and suppress spreading \cite{schreiber2011,crespi,zeng,coined2023}. Coin-position entanglement can also be reduced in statically disordered walks. This behavior should be distinguished from dynamic disorder, which can generate nearly maximal coin-position entanglement even when the ballistic transport characteristic of the ordered walk is degraded \cite{vieira2013,vieira2014}. Hence, strong entanglement does not in itself imply efficient spatial propagation.

A particularly simple form of spatial inhomogeneity is obtained by introducing a local coin or phase defect into an otherwise homogeneous walk. Previous studies have shown that a single defect can trap a fraction of the walker near the defective site and that localization depends on the defect phase, the initial coin and the defect position \cite{konno,wojcik,zhang,teles}. Zhang et al.~\cite{zhang} also considered a symmetric pair of phase defects at $j=\pm1$, illustrating probability trapping for a selected initial coin state.

Reflection, transmission, trapping, and resonance in walks containing one or more defects have also been investigated \cite{li,chen,resonance}. In particular, Lam and Szeto \cite{lam2015} used transfer matrices to describe scattering by multiple phase defects and showed that two identical defects can exhibit perfect transmission at several quasimomenta, analogous to the Ramsauer effect. Related resonant-tunneling phenomena, including perfect transmission through double-well configurations, have also been established for discrete-time quantum walks \cite{matsue2019}. These studies highlight the importance of interference between successive scattering events, but the transmission of an incident plane wave is distinct from the velocity distribution of a walker initially localized between the defects. The coexistence of localized and ballistic components has been established for a walk with a single defect \cite{konno2013}. Weak limit theorems for inhomogeneous walks, including explicit results for a two-phase walk with a single defect \cite{endo2016} and general scattering-theoretic results \cite{suzuki2016,richard}, provide a complementary description of the long-time transport. 

Although defects are often discussed in connection with localization, they need not always impede transport: a single phase defect can enhance the variance for selected initial states \cite{zhang}, and suitable complex hopping phases can enhance the spreading of delocalized states in continuous-time quantum walks \cite{cordeiro}. More generally, even fully unitary reflecting boundaries can produce a nontrivial dependence of spreading on the initial spatial profile \cite{dantas}. These observations motivate a complementary question: can a sparse, static arrangement of defects improve both the spatial spreading and the entangling capability of a coined walk, while limiting the amount of probability retained in the defective region?

In the present work, motivated by the single-defect comparison of Teles and Amorim \cite{teles}, we investigate two identical phase defects located symmetrically about the starting site. Unlike spatial disorder, their positions and phases are deterministic. Our objective is not to maximize localization, nor to establish that two defects necessarily outperform one, but to identify phase and separation regimes in which enhanced ballistic spreading and enhanced coin-position entanglement coexist. The joint assessment of these two observables, constrained by probability accumulation and tested against changes in the initial coin, is the focus of the present investigation. Previous numerical investigations of symmetric Fourier defects \cite{patrick} identified enhancements of ballistic spreading and coin-position entanglement at selected defect distances. Here, we embed the Fourier coin in a continuous family of phase defects, establish an exact gauge equivalence between the global- and relative-phase models for position observables, and quantify the robustness of simultaneous enhancements using the Haar measure over initial coin states. This approach separates the effects of a local phase on transport from those on the coin-position partition, and avoids treating every enhancement as a consequence of stronger localization. 

To complement the scattering studies cited above, we determine how the localized and propagating components of an initially localized walker contribute to its asymptotic variance. For $d=2$ and $\theta=\pi$, the exact velocity moments establish ballistic enhancement for every pure initial coin state, while the Airy analysis shows that this enhancement can coexist with a reduction of the leading ballistic-front intensity. We use the same general resolvent to evaluate the spectral weights and velocity moments at $0.62\pi$, the phase maximizing the sampled mean entanglement gains, and obtain a closed expression for the phase dependence of the leading Airy-front intensity at $d=2$.

The remainder of this work is organized as follows. Section~\ref{sec:model} introduces the model, observables and equal-area Haar quadrature. Section~\ref{sec:gauge} establishes the gauge equivalence. Section~\ref{sec:ent} presents the phase and distance scans, compares the entanglement responses of the two models, and examines selected finite-time effects. Section~\ref{sec:robust} analyzes the initial-state maps, exact symmetry relations and robustness of simultaneous gains. Section~\ref{sec:spectral} derives the localized and propagating spectral contributions, the asymptotic velocity moments, and the ballistic-front scaling for the two phases selected by the mean enhancements at $d=2$, and Sec.~\ref{sec:conclusion} summarizes the findings.

\section{Theoretical model}\label{sec:model}

In this section, we introduce the theoretical framework for a discrete-time quantum walk with two symmetric phase defects. We define the global- and relative-phase modifications of the Hadamard coin and introduce the observables used to characterize probability accumulation, ballistic spreading, and coin-position entanglement. We then establish the temporal averages and normalized quantities, describe the Haar averaging procedure over initial coin states, and present the numerical strategy employed throughout this work.

\subsection{Discrete-time quantum walk with symmetric defects}

The Hilbert space of the walker is $\mathcal H=\mathcal H_C\otimes\mathcal H_P$, with $\mathcal H_C=\mathbb C^2$ spanned by $\{\ket{\up},\ket{\down}\}$ and $\mathcal H_P=\ell^2(\mathbb Z)$ spanned by the position states $\{\ket{j}\}_{j\in\mathbb Z}$. Throughout this work the walker starts at the origin in the separable state
\begin{equation}
\ket{\Psi(0)}=\ket{\psi_C}\otimes\ket{0},\label{eq:init}
\end{equation}
where the initial coin is parameterized on the Bloch sphere as
\begin{equation}
\ket{\psi_C}=\cos\frac{\alpha}{2}\ket{\up}+e^{i\beta}\sin\frac{\alpha}{2}\ket{\down},\label{eq:coininit}
\end{equation}
with $\alpha\in[0,\pi]$ and $\beta\in[0,2\pi)$. The evolution after $t$ steps is $\ket{\Psi(t)}=U^t\ket{\Psi(0)}$, where
\begin{equation}
U=S\mathcal C,\qquad \mathcal C=\sum_j C(j)\otimes\ket{j}\bra{j},\label{eq:U}
\end{equation}
and the conditional shift is
\begin{equation}
S=\sum_j\big(\ket{\up}\bra{\up}\otimes\ket{j+1}\bra{j}+\ket{\down}\bra{\down}\otimes\ket{j-1}\bra{j}\big).\label{eq:shift}
\end{equation}
We place identical defects at the sites $j=\pm d$, where $d\geq1$ is the distance from the origin (the separation is $2d$), and use the Hadamard coin $H=(\sigma_x+\sigma_z)/\sqrt{2}$ elsewhere. Define $\chi_j=\delta_{j,d}+\delta_{j,-d}$, $z_j=e^{i\theta\chi_j}$ and $D_j=\operatorname{diag}(1,z_j)$. The two coin prescriptions are
\begin{align}
 C_G(j)&=z_jH,\label{eq:G}\\
 C_R(j)&=D_jHD_j=\frac{1}{\sqrt2}
 \begin{pmatrix}1&z_j\\z_j&-z_j^2\end{pmatrix}.\label{eq:R}
\end{align}
Both are unitary and reduce to the same homogeneous walk at $\theta=0$ (modulo $2\pi$). At $\theta=\pi/2$, the relative-phase coin at either defect becomes the two-dimensional Fourier coin $F=2^{-1/2}\begin{pmatrix}1&i\\i&1\end{pmatrix}$, in the convention of Ref.~\cite{teles}. The label relative-phase refers to the additional coin-dependent phase in Eq.~\eqref{eq:R}; its determinant also carries a phase, so it is not a determinant-one perturbation. Neither changes the moduli of the coin matrix elements.

Writing
\begin{equation}
\ket{\Psi(t)}=\sum_j[a_j(t)\ket{\up}+b_j(t)\ket{\down}]\otimes\ket j,
\end{equation}
the recurrences for the relative-phase model are
\begin{align}
a_j(t+1)&=\frac{a_{j-1}(t)+z_{j-1}b_{j-1}(t)}{\sqrt2},\\
b_j(t+1)&=\frac{z_{j+1}a_{j+1}(t)-z_{j+1}^{2}b_{j+1}(t)}{\sqrt2}.
\end{align}
For the global-phase model, both outgoing amplitudes at a site are multiplied by $z_j$ after the Hadamard operation. These recurrences make the phase dependence explicit at the departure site. At each time step $t$, the evolution accounts for all positions within the light cone, $-t\leq j\leq t$, with the same parity as $t$, thereby avoiding artificial boundary effects.

\subsection{Probability accumulation and ballistic spreading}

The probability to find the walker at $j$ is
\begin{equation}
P(j,t)=|a_j(t)|^2+|b_j(t)|^2,\qquad \sum_jP(j,t)=1.
\end{equation}
The probability accumulated in the defective region, including both defect sites, is
\begin{equation}
P_d(t)=\sum_{j=-d}^{d} P(j,t).\label{eq:Pd}
\end{equation}
This observable detects retention between and at the defects. A finite value at finite time does not, by itself, prove spectral localization: slowly escaping components and bound states with support outside this interval must be distinguished.

The first two position moments are given by
\begin{equation}
m_n(t)=\sum_j j^nP(j,t),\qquad n=1,2.
\end{equation}
We define the variance and its dimensionless ballistic coefficient by
\begin{equation}
\sigma^2(t)=m_2(t)-m_1^2(t),\qquad B(t)=\frac{\sigma^2(t)}{t^2}.\label{eq:B}
\end{equation}
This definition distinguishes spreading from directed motion. For ballistic dynamics, $B(t)$ approaches a positive constant if the rescaled moments converge. The reference Hadamard walk has asymptotic coefficient
\begin{equation}
B_{\HH}^{\infty}=c-c^2(r_x+r_z)^2,\quad c=1-1/\sqrt2,\label{eq:hadB}
\end{equation}
where $\bm r=(\sin\alpha\cos\beta,\sin\alpha\sin\beta,\cos\alpha)$ is the initial Bloch vector \cite{nayak,konnoLimit}. In particular, the $+y$ coin yields $B_{\HH}^{\infty}=c$. We use the numerical reference at the same time window rather than substituting the limiting expression when constructing finite-time ratios.

\subsection{Coin-position entanglement}

Since the total state is pure, the von Neumann entropy of the reduced coin state is a measure of the coin-position entanglement \cite{bennett,abal}. The reduced density operator is
\begin{equation}
\rho_C(t)=\Tr_P\ket{\Psi(t)}\bra{\Psi(t)}=
\begin{pmatrix} A(t)&\gamma(t)\\\gamma^*(t)&1-A(t)\end{pmatrix},
\end{equation}
with $A(t)=\sum_j|a_j(t)|^2$ and $\gamma(t)=\sum_j a_j(t)b_j^*(t)$. Its eigenvalues are
\begin{equation}
\lambda_\pm(t)=\frac{1\pm\sqrt{[2A(t)-1]^2+4|\gamma(t)|^2}}{2},
\end{equation}
and the entanglement entropy, in bits, is
\begin{equation}
S_E(t)=-\sum_{s=\pm}\lambda_s(t)\log_2\lambda_s(t).\label{eq:SE}
\end{equation}
It ranges from zero for a product state to unity for a maximally entangled coin and position. In particular, maximal entanglement requires balanced coin populations and vanishing total coin coherence. These conditions need not coincide with those maximizing the spatial variance.

\subsection{Temporal averages and normalized observables}\label{sec:metrics}

The finite-time observables may exhibit persistent or slowly decaying oscillations, due in part to the parity of the accessible lattice and interference between stationary components. For any $Q\in\{P_d,B,S_E\}$, we define
\begin{equation}
\overline Q(\theta;d,\psi_C)=
\frac{1}{N_{\rm avg}}
\sum_{t=t_i}^{t_f}
Q(t;\theta,d,\psi_C),
\label{eq:tavg}
\end{equation}
where $t_i=t_f-N_{\rm avg}+1$. In particular, the factor $t^{-2}$ in Eq.~\eqref{eq:B} is applied before averaging. Thus, we average the instantaneous entropy and ballistic spreading coefficient rather than compute these quantities from the time-averaged reduced density matrix or position distribution.

To quantify the effects of the defects on coin-position entanglement and ballistic spreading, we introduce the dimensionless ratios
\begin{align}
\eta_{S_E}&=\frac{\overline S_E(\theta)}
{\overline S_E(0)},&
\eta_B&=\frac{\overline B(\theta)}
{\overline B(0)}.
\label{eq:etas}
\end{align}
The denominator in each ratio is evaluated for the same initial coin state, $d$, $t_f$, and $N_{\rm avg}$. Values of $\eta_{S_E}>1$ and $\eta_B>1$ indicate enhancements of coin-position entanglement and ballistic spreading, respectively, relative to the homogeneous Hadamard walk ($\theta=0$).

Unlike entanglement and ballistic spreading, the accumulated probability is characterized directly by its absolute temporal average $\overline{P}_d$. This quantity measures the mean occupation probability of the region $[-d,d]$, including both defects, during the averaging window, although it does not necessarily coincide with the spectral weight of localized states. Taken together, $\overline{P}_d$, $\eta_B$, and $\eta_{S_E}$ allow us to identify configurations that simultaneously enhance coin-position entanglement and ballistic spreading while limiting probability accumulation in the region between and at the defects.

\subsection{Haar averages}\label{sec:measure}

For a pure initial coin, the rotationally invariant (Haar) probability measure on the Bloch sphere is
\begin{equation}
 d\mu_{\rm Haar}=\frac{\sin\alpha}{4\pi}\,d\alpha\,d\beta.
\end{equation}
A uniform grid in the polar and azimuthal angles does not implement this measure: it overweights the polar regions. Instead, setting $u=\cos\alpha$, the Haar average of a state-resolved observable $Q$ becomes
\begin{align}
\ha{Q}&=\frac{1}{4\pi}\int_0^{2\pi}d\beta
 \int_{-1}^{1}du\,Q(\arccos u,\beta) .\label{eq:haar}
\end{align}
Here and below, $Q\in\{\overline{P}_d,\eta_B,\eta_{S_E}\}$ unless explicitly specified otherwise. We approximate Eq.~\eqref{eq:haar} by a deterministic midpoint quadrature on a $100\times200$ grid,
\begin{align}
 u_m&=1-\frac{2m-1}{N_u},&\alpha_m&=\arccos u_m,\nonumber\\
 \beta_n&=\frac{2\pi(n-1/2)}{N_\beta},&
 (N_u,N_\beta)&=(100,200),\label{eq:haargrid}
\end{align}
where $m=1,\ldots,N_u$ and $n=1,\ldots,N_\beta$. Every cell has the same Haar measure $1/N_q$, with $N_q=N_uN_\beta=20000$. Thus the discrete estimates are
\begin{equation}
\ha{Q}\simeq\frac{1}{N_q}\sum_{m,n}Q(\alpha_m,\beta_n).\label{eq:avggrid}
\end{equation}
The sampled points are distinct and do not include the poles. Equal area does not imply equal pairwise angular distances, and the estimate is a quadrature rather than a random Monte Carlo sample. The grid is closed under complex conjugation, antipodal inversion and the coin rotation discussed in Sec.~\ref{sec:symmetry}.

The Haar average is applied directly to the accumulated probability $\overline{P}_d$. For the normalized observables in Eq.~\eqref{eq:etas}, the ratios are evaluated for each initial coin state before averaging. Thus, for $Q\in\{S_E,B\}$,
\begin{equation}
\ha{\eta_Q}=
\haB{\frac{\overline{Q}(\theta)}{\overline{Q}(0)}},
\label{eq:meanratio}
\end{equation}
This procedure assigns equal weight to the relative gain of each initial coin state and, in general, differs from taking the ratio of the corresponding Haar averages.

The mean of individual ratios weights each initial state equally, whereas the ratio of means weights its relative gain by its homogeneous reference. In particular, entropy and variance are evaluated for individual pure states, not for an evolved maximally mixed coin. For a linear observable, the Haar mean can instead be evaluated using the mean input density matrix $I/2$. A useful benchmark for the unnormalized asymptotic homogeneous ballistic coefficient is $\ha{B_{\HH}^{\infty}}=c-2c^2/3\simeq0.23570$, from Eq.~\eqref{eq:hadB} and $\ha{r_i r_j}=\delta_{ij}/3$; this is not used in place of the finite-time reference.

\subsection{Numerical strategy}\label{sec:numerics}

The numerical evolution is implemented in double precision in Fortran on the full accessible light cone, retaining only the positions with the same parity as the time step. By linearity, only the two orthogonal initial states $\ket{\up,0}$ and $\ket{\down,0}$ need to be propagated for each walk. All other initial coin states are reconstructed by linear superposition. More explicitly, let $V_t$ be the isometry whose columns are these two evolved states. For each observable operator $O$, its expectation is computed from the $2\times2$ matrix $V_t^\dagger O V_t$ and the initial coin density matrix $(I+\bm{r}\cdot\bm{\sigma})/2$. The operators used are the
projector onto $[-d,d]$, the rescaled position $j/t$ and its square, and the coin population and coherence operators. The variance and entanglement entropy are reconstructed at each sampled time before temporal averaging. The norm and mutual orthogonality of the propagated basis states are checked during the averaging window. This strategy avoids evolving the walker independently for each initial coin state.

The main numerical calculations are performed for both global- and relative-phase defects using $d=1,\ldots,6$,
$\theta_k=k\pi/100$ ($k=0,\ldots,100$), $t_f=10^5$, and $N_{\rm avg}=1000$. The phase interval $[0,\pi]$ is sufficient owing to the conjugation symmetry discussed in Sec.~\ref{sec:symmetry}. For each type of defect, the
606 distance--phase configurations are evaluated over the same ensemble of 20000 initial coin states. The two models
are evolved independently, allowing a numerical verification of their exact gauge equivalence for position observables and a direct comparison of their coin-position entanglement. The homogeneous references for entanglement and ballistic spreading are evaluated for the same initial coin state and time window and are independent of $d$.

Complementary calculations for relative-phase defects are performed using the same equal-area grid and $N_{\rm avg}=1000$, but extending the evolution to $t_f=10^6$ at $\theta=\pi$ and $d=2,4,6,12$. These calculations allow us to assess finite-time effects and investigate whether substantial enhancements persist at larger defect distances.

For each observable $Q\in\{\overline{P}_d,\eta_B,\eta_{S_E}\}$, we compute the Haar-average estimates and the pointwise sampled extrema,
\begin{equation}
Q_{\min}=\min_{m,n}Q_{mn},\qquad
Q_{\max}=\max_{m,n}Q_{mn}.
\label{eq:envelope}
\end{equation}
The extrema are determined independently for each observable and defect configuration. Consequently, the initial states attaining either envelope may change as $\theta$ or $d$ varies. These extrema characterize the sampled ensemble rather than the exact extrema over the continuous Bloch sphere. The same state-resolved data are used to construct equal-area maps of the observables and to quantify the fraction of initial states exhibiting simultaneous enhancements. The phase--distance data analysis and graphical post-processing are performed using Wolfram
Mathematica. The spectral calculations in Sec.~\ref{sec:spectral} for $\theta=0.62\pi$ use Python with NumPy, SciPy, and mpmath, including Gauss--Legendre quadrature of the continuum moments and 50-digit evaluation of the
gap-pole residues. Independent direct propagations at $t=6000$ and $20000$ in Python provide additional checks. For the velocity distributions and front-scaling comparisons in Sec.~\ref{sec:spectral}, direct propagation is extended
to $t=10^5$ using a parity-restricted implementation in C++. For the linear position probabilities, the Haar average is obtained exactly by averaging the evolutions of two orthogonal initial coin states, rather than by sampling the 20000-state ensemble. The continuum density is integrated over the velocity bins by Gauss--Legendre quadrature.

ChatGPT (OpenAI) assisted in the development and revision of numerical and graphical processing routines and in the
analysis and verification of numerical and analytical results. Further details are provided in the AI Use Disclosure section.

\section{Gauge equivalence and transport}\label{sec:gauge}

Although the global- and relative-phase defects modify the
Hadamard coin in different ways, their effects on the quantum
walk are closely related. In this section, we establish an exact
gauge transformation connecting the two models and
examine its consequences for position observables and
coin-position entanglement. We also discuss the distinction
between probability accumulation in the defective region and
the enhancement of ballistic spreading.

\subsection{Exact relation between the two defect models}
The global-phase modification in Eq.~\eqref{eq:G} generalizes the phase-defect construction used to study trapping \cite{wojcik,zhang,li}. The relative-phase coin in Eq.~\eqref{eq:R} connects directly to the coin introduced by Teles and Amorim \cite{teles}. Although their local matrices differ, for the same initial coin localized at a nondefective site the two walks have identical position probabilities.

To show this, let $f_j$ be a unit-modulus scalar satisfying
\begin{equation}
f_j/f_{j-1}=z_j^{-1},\qquad f_{-1}=f_0=1,\label{eq:f}
\end{equation}
where the latter choice is possible because $d\ge1$. For example,
\begin{equation}
f_j=\exp\!\left[-i\theta\left(\sum_{\ell\le j}\chi_\ell-1\right)\right].
\end{equation}
Define a position-dependent, diagonal unitary transformation
\begin{equation}
\mathcal G=\sum_j\big(f_{j-1}\ket{\up}\bra{\up}
+ f_j\ket{\down}\bra{\down}\big)\otimes\ket j\bra j.\label{eq:gauge}
\end{equation}
At any departure site $j$, the ratios of final to initial gauge factors multiplying the four amplitudes of the global-phase coin are, with rows labeled by the outgoing coin and columns by the incoming coin,
\begin{equation}
\begin{pmatrix}
 f_j/f_{j-1}&f_j/f_j\\
 f_{j-1}/f_{j-1}&f_{j-1}/f_j
\end{pmatrix}
=\begin{pmatrix}z_j^{-1}&1\\1&z_j\end{pmatrix}.
\end{equation}
Multiplying these entries by those of $z_jH$ gives $D_jHD_j$. Consequently, the full step operators obey
\begin{equation}
 U_R=\mathcal G U_G\mathcal G^\dagger.\label{eq:Ugauge}
\end{equation}
This relation is a specific realization of the unitary equivalence of one-dimensional quantum walks discussed
in Ref.~\cite{ohno2016}. Because $\mathcal G\ket{\psi_C,0}=\ket{\psi_C,0}$, Eq.~\eqref{eq:Ugauge} implies at every time
\begin{equation}
a_j^{R}=f_{j-1}a_j^{G},\qquad b_j^{R}=f_j b_j^{G}.
\end{equation}
Hence $P_R(j,t)=P_G(j,t)$ for every $j$, $t$, $\theta$ and initial coin in Eq.~\eqref{eq:init}. All position moments, $P_d$, $B$, and their temporal and ensemble averages are identical. The normalized ballistic spreading coefficient $\eta_B$ also coincides. This result is not restricted to symmetric placement; the gauge construction applies to arbitrary local scalar phases on the infinite line, with the initial coin transformed if the initial position itself is defective. In particular, at a defect at the origin, using the same numerical values of $\alpha,\beta$ for the two walks does not generally prepare gauge-related initial states. This distinction is consistent with the shifted dependence on the initial azimuth found in single-defect studies \cite{teles}.

The transformation in Eq.~\eqref{eq:gauge} is not generally a product of an independent coin unitary and a position unitary. It preserves the diagonal entries of the reduced coin state but changes the coherence according to
\begin{align}
\gamma_R(t)&=\sum_j z_j a_j^G(t)b_j^{G*}(t)\nonumber\\
&=\gamma_G(t)+(e^{i\theta}-1)\sum_{j=\pm d}a_j^G(t)b_j^{G*}(t).\label{eq:gammagauge}
\end{align}
In particular,
\begin{equation}
|\gamma_R-\gamma_G|\le |\sin(\theta/2)|\sum_{j=\pm d} P_G(j,t),\label{eq:boundcoh}
\end{equation}
by $2|ab^*|\le |a|^2+|b|^2$. Thus, the entanglement may differ between the two walks, even though the entire position distribution agrees. To see how the coherence affects the entropy, define $L(t)=\sum_{j=\pm d}a_j^G(t)b_j^{G*}(t)$ and $\delta\gamma(t)=(e^{i\theta}-1)L(t)$. The squared coherence changes by
\begin{equation}
|\gamma_R|^2-|\gamma_G|^2
=2\operatorname{Re}(\gamma_G^*\delta\gamma)
+|\delta\gamma|^2.\label{eq:cohchange}
\end{equation}
At fixed coin population $A$, the entropy decreases monotonically with the modulus of the coherence, as follows from the reduced-coin eigenvalues. The interference term in Eq.~\eqref{eq:cohchange} can have either sign; hence no general ordering of the entanglement entropies follows. Equation~\eqref{eq:boundcoh} bounds the coherence difference by the occupation of the two defect sites, which in turn is bounded by $P_d(t)$. Moreover, when $t$ and $d$ have opposite parity, neither defect site is accessible and the two reduced coin states coincide exactly. For an even averaging window such as ours, this equality holds at half of the sampled times. A small defect-site occupation thus provides a mechanism for the similarity of the time-averaged entanglements, without requiring them to be identical. We quantify their differences in Sec.~\ref{sec:phase} before focusing on $C_R$, which includes the Fourier defects, in the subsequent distance and initial-state analyses.

\subsection{Accumulation versus enhanced spreading}

A single phase defect at the origin can generate localized eigenstates, and its overlap with the initial state determines how much weight remains near the defect \cite{konno,wojcik,zhang,teles}. Off-origin defects and pairs of scatterers introduce additional reflected and transmitted components and can produce resonant behavior \cite{li,chen,resonance}. The symmetric geometry adopted here differs from complete confinement: the outer parts of the lattice are infinite and a propagating component can escape. For that reason, a nonzero accumulation probability does not exclude a ballistic component. This distinction is essential when judging whether a phase improves the overall spatial variance.

\section{Phase and separation control of spreading and entanglement}\label{sec:ent}

The defect phase and the distance of the defects from the origin provide two independent parameters for controlling the quantum-walk dynamics. In this section, we investigate how these parameters affect probability accumulation, ballistic spreading, and coin-position entanglement. We characterize both the Haar-averaged behavior and the sensitivity of these observables to the initial coin state. Particular attention is devoted to identifying regimes in which substantial enhancements of spreading and entanglement coexist with low probability accumulation, as well as to assessing the finite-time dependence of these results. The phase scan explicitly compares global- and relative-phase defects; unless stated otherwise, the subsequent distance scan, initial-state maps and robustness analysis refer to relative-phase defects.

\subsection{Phase dependence at short distances}\label{sec:phase}
\begin{figure*}[t]
\centering
\includegraphics[width=\textwidth]{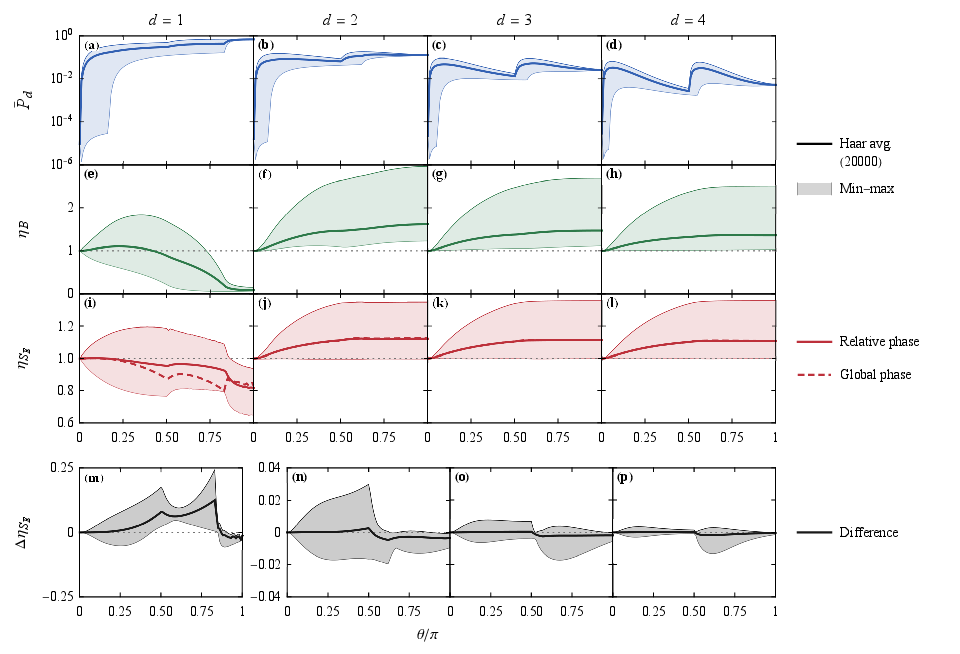}
\caption{Time-averaged accumulated probability $\overline{P}_d$ (first row), normalized ballistic spreading coefficient $\eta_B$ (second row), normalized coin-position entanglement $\eta_{S_E}$ (third row), and the state-resolved difference $\Delta\eta_{S_E}=\eta_{S_E}^{(R)}-\eta_{S_E}^{(G)}$ (fourth row) as functions of the defect phase $\theta/\pi$ for symmetric defects at $j=\pm d$. Columns correspond to $d=1,2,3,4$ from left to right. The position observables in the first two rows are identical for both types of defects. Solid lines represent Haar-average estimates over 20000 initial coin states sampled uniformly in area on the Bloch sphere; the red dashed lines in the third row show the corresponding global-phase means. Shaded regions indicate sampled minima and maxima at each phase, with the third-row envelopes referring to relative-phase defects only and the fourth-row envelopes to differences evaluated for the same initial state. Horizontal dotted lines indicate $\eta_B=\eta_{S_E}=1$ or $\Delta\eta_{S_E}=0$, as appropriate. Note the different vertical scales in panel (m) and panels (n)--(p). All temporal averages use the last $N_{\rm avg}=1000$ steps of walks with $t_f=10^5$.}
\label{Fig1}
\end{figure*}

Figure~\ref{Fig1} shows the phase dependence over $0\le\theta\le\pi$ for $d=1,2,3,4$. Each column corresponds to one distance. The first three rows display $\overline{P}_d$ on a logarithmic scale, followed by $\eta_B$ and $\eta_{S_E}$ on linear scales. Global- and relative-phase defects give the same first two observables by Eq.~\eqref{eq:Ugauge}. Over the full numerical scan, the maximum absolute state-resolved deviations between the independently evolved models are approximately $2.7\times10^{-12}$ for $\overline{P}_d$ and $2.3\times10^{-14}$ for $\eta_B$, consistent with the exact equivalence. The third row compares their entropy ratios, and the fourth row resolves their differences. At $\theta=0$, both ratios equal unity in either model. The shaded bands characterize the range of individual responses rather than statistical confidence intervals. We first discuss the common transport results and the relative-phase entropy curves, and then compare the two entropy responses explicitly.

For $d=1$ [panels (a), (e), and (i)], the vicinity of $\theta=\pi$ is unfavorable: the Haar means of $\overline{P}_d$, $\eta_B$, and $\eta_{S_E}^{(R)}$ are approximately $0.6775$, $0.0798$, and $0.8174$, respectively. 
For relative-phase defects, both mean gains are positive only at the first 16 nonzero sampled phases, $0.01\leq\theta/\pi\leq0.16$, whereas for global-phase defects this interval extends only to $\theta/\pi=0.13$. The maximum mean entropy ratio is $1.0023$ at $0.09\pi$, and the maximum mean ballistic ratio is $1.1054$ at $0.23\pi$. Nevertheless, the upper envelopes show that selected initial states can benefit even when the ensemble does not. The pronounced accumulation near $\pi$ is accompanied by a severe suppression of spreading for the entire sampled ensemble.

Increasing the distance to $d=2$ [panels (b), (f), and (j)] changes this behavior. At $\theta=0.62\pi$ the relative-phase mean entropy ratio attains its largest value over the full distance--phase scan, $1.12224$, with $\ha{\eta_B}=1.50078$ and $\ha{\overline{P}_d}=0.11466$. At $\theta=\pi$, the mean ballistic ratio reaches its scan maximum of $1.61758$, while the mean entropy ratio is $1.12132$. The largest individual ballistic ratio, $2.95964$, also occurs there, but the entropy envelope extends slightly below unity. The Fourier coin at $\theta=\pi/2$ provides a smaller mean occupation ($0.06471$) with mean ratios $\ha{\eta_B}=1.46552$ and $\ha{\eta_{S_E}^{(R)}}=1.11198$. The phases maximizing the two mean gains thus need not coincide.

For $d=3,4$ [columns 3 and 4], accumulation becomes much smaller, while the mean entropy gain changes relatively little. The largest mean entropy ratios are $1.11239$ at $0.79\pi$ and $1.10834$ at $0.69\pi$, respectively. Their largest mean ballistic ratios are $1.47002$ at $\pi$ and $1.36293$ at $0.75\pi$. At all 100 nonzero sampled phases, both mean ratios exceed unity for every distance $2\le d\le6$ for both types of defects. This statement refers to the discrete phase scan and to the means, not to all individual states or all continuous phases. The lower envelopes and the fractions discussed in Sec.~\ref{sec:joint} quantify the distinction.

A particularly sharp change of accumulation occurs immediately above the Fourier phase. For example, at $d=4$, changing $\theta/\pi$ from $0.50$ to $0.51$ increases the mean accumulation from $2.695\times10^{-3}$ to $1.255\times10^{-2}$; at $d=6$, the corresponding increase is from $1.28\times10^{-4}$ to $1.01\times10^{-2}$. The lower envelope changes much less than the upper envelope. This behavior indicates strongly state-dependent retention and motivates a closer study of scattering or localized spectral components near this phase. The finite phase grid and finite evolution time do not establish a discontinuity or a bound-state threshold.

To compare the entanglement responses, we define the state-resolved difference
\begin{equation}
\Delta\eta_{S_E}(\theta,d;\bm r)
=\eta_{S_E}^{(R)}(\theta,d;\bm r)
-\eta_{S_E}^{(G)}(\theta,d;\bm r).
\label{eq:deltaeta}
\end{equation}
Since both models have the same homogeneous reference for each initial state, this difference equals
$(\overline S_E^{(R)}-\overline S_E^{(G)})/\overline S_E(0)$.
Positive values indicate a larger normalized entanglement for the relative-phase defects, not necessarily an enhancement over the homogeneous walk. The mean difference equals the difference of the two Haar means, whereas its extrema must be evaluated from paired initial states, rather than by subtracting the extrema of the separate envelopes.

The difference is most pronounced at $d=1$ [panels (i) and (m)]. At $\theta=0.83\pi$, the relative- and global-phase Haar means are approximately $0.92448$ and $0.79895$, giving the largest mean difference, $0.12554$, over the main scan. The maximum absolute difference for an individual sampled state is $0.24433$, also at this phase. Thus relative-phase defects can mitigate the suppression of entanglement at short distances, even though they do not restore the mean ratio to unity in this example. The sign of the mean difference reverses near $\pi$, illustrating the absence of a universal ordering.

For $d=2,3,4$ [panels (j)--(l) and (n)--(p)], the two mean curves nearly coincide. The maximum absolute mean differences over the phase scan decrease from $4.65\times10^{-3}$ at $d=2$ to $2.48\times10^{-3}$ and $1.70\times10^{-3}$ at $d=3$ and $4$, respectively; the corresponding maximum absolute state-resolved differences are $2.99\times10^{-2}$, $1.71\times10^{-2}$, and $1.32\times10^{-2}$. The smaller vertical scale of the last three panels makes these differences visible. The trend continues at $d=5,6$, with maximum absolute mean differences of approximately $1.31\times10^{-3}$ and $1.00\times10^{-3}$. The relative-phase mean tends to be larger at lower phases and the global-phase mean at higher phases, although the crossover depends on distance and individual responses can differ from the mean. At $d=2$ and $\theta=0.62\pi$, the global-phase mean reaches $1.12690$, compared with $1.12224$ for the relative-phase defects. Both models therefore exhibit qualitatively similar mean enhancements at these distances. The decreasing discrepancy is consistent with the coherence bound in Eq.~\eqref{eq:boundcoh} and the reduced probability accumulation at larger distances, but the finite-time data do not establish an exact decay law for the entropy difference. This close agreement, together with exact transport equivalence and the Fourier-coin limit of $C_R$, motivates the focus on relative-phase defects in the subsequent distance scans and initial-state maps. The two defect types are considered again in the analysis of simultaneous-gain robustness.

\subsection{Distance dependence and finite-time effects}\label{sec:distance}
\begin{figure*}[t]
\centering
\includegraphics[width=\textwidth]{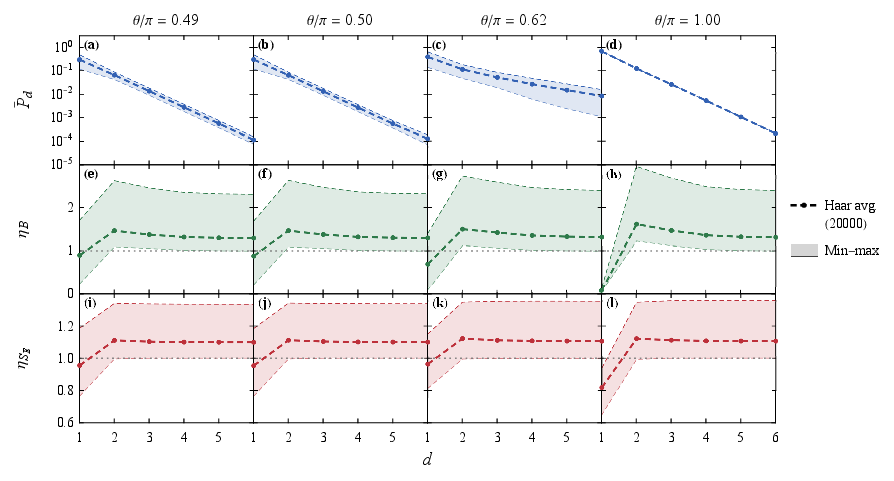}
\caption{Time-averaged accumulated probability $\overline{P}_d$ (top row), normalized ballistic spreading coefficient $\eta_B$ (middle row), and normalized coin-position entanglement $\eta_{S_E}$ (bottom row) as functions of the defect distance $d$ for symmetric relative-phase defects at $j=\pm d$. Columns from left to right correspond to $\theta=0.49\pi$, $0.50\pi$, $0.62\pi$, and $\pi$. Filled circles represent Haar-average estimates over 20000 initial coin states sampled uniformly in area on the Bloch sphere, while shaded regions indicate the minimum and maximum values over the sampled states at each $d$. Dashed lines connecting means and envelope boundaries serve as guides to the eye. Horizontal dotted lines indicate $\eta_{S_E}=\eta_B=1$. All quantities use temporal averages over the last $N_{\rm avg}=1000$ steps of walks with $t_f=10^5$. The rightmost marker of each panel corresponds to $d=6$.}
\label{Fig2}
\end{figure*}

Figure~\ref{Fig2} complements the phase scan by varying $d$ from 1 to 6 at four selected phases. The phases $0.49\pi$ and $0.50\pi$ probe the low-accumulation regime adjacent to the sharp increase observed just above the Fourier phase, whereas $0.62\pi$ and $\pi$ maximize the mean entropy and ballistic ratios, respectively, at $d=2$. The first two columns exhibit very similar behavior, in contrast to the larger retention at $0.62\pi$. The markers are the six calculated values of $d$, and the dashed lines and filled bands only guide the eye between these discrete distances.

The first row reveals the rapid decrease in accumulation with distance. For $\theta=0.49\pi$, $\ha{\overline{P}_d}$ decreases from $0.06526$ at $d=2$ to $1.14\times10^{-4}$ at $d=6$. The corresponding values at $\theta=0.62\pi$ are $0.11466$ and $8.42\times10^{-3}$, illustrating a less rapid decrease and a broader relative spread among initial states. At $\pi$, the accumulation is independent of the initial coin, so the band collapses to a single curve (see Sec.~\ref{sec:symmetry}). It decreases from $0.12527$ at $d=2$ to $2.15\times10^{-4}$ at $d=6$.

The middle row ($\eta_B$) and bottom row ($\eta_{S_E}$) show that at all four phases the mean enhancements peak at $d=2$ within the sampled distances and subsequently decrease much more slowly than accumulation. In particular, comparing $d=4$ and $d=6$ over the entire 101-phase scan gives maximum absolute differences of $0.04884$ in $\ha{\eta_B}$ and $0.00200$ in $\ha{\eta_{S_E}}$; between $d=5$ and $d=6$ these are reduced to $0.01273$ and $0.00063$. These differences support a tendency toward stabilization of the gain curves, not exact distance independence. The residual differences in spreading and in probability accumulation remain physically relevant. This is why Fig.~\ref{Fig1} displays distances up to 4 and Fig.~\ref{Fig3} concentrates on $d=2,4$, while retaining $d=5,6$ in the distance scan and robustness analysis.

Table~\ref{tab:examples} summarizes selected configurations illustrating the trade-off between probability accumulation and mean enhancements. It also includes the fractions of initial states exhibiting simultaneous gains above $0\%$ and $5\%$, as defined in Sec.~\ref{sec:joint}.

\begin{table*}[t]
\caption{Selected configurations for relative-phase defects from the equal-area quadrature. The means are arithmetic averages of the state-resolved quantities; $F_0$ and $F_{0.05}$ are percentages of the same 20000 initial states with simultaneous gains strictly above $0\%$ and $5\%$, respectively [Eq.~\eqref{eq:frac}]. All entries use $N_{\rm avg}=1000$. The last four rows are complementary longer-time calculations at $\theta=\pi$.}\label{tab:examples}
\centering
\begin{tabular}{rrrrrrrr}
\toprule
$d$ & $\theta/\pi$ & $t_f$ & $\ha{\overline{P}_d}$ & $\ha{\eta_B}$ & $\ha{\eta_{S_E}}$ & $F_0$ (\%) & $F_{0.05}$ (\%)\\
\midrule
2 & 0.50 & $10^5$ & 0.064707 & 1.46552 & 1.11198 & 97.76 & 67.10\\
2 & 0.62 & $10^5$ & 0.114659 & 1.50078 & 1.12224 & 97.64 & 74.69\\
2 & 1.00 & $10^5$ & 0.125273 & 1.61758 & 1.12132 & 96.78 & 74.06\\
4 & 0.49 & $10^5$ & $2.7793\times10^{-3}$ & 1.31791 & 1.10026 & 99.32 & 57.10\\
4 & 1.00 & $10^5$ & $5.3439\times10^{-3}$ & 1.35975 & 1.10779 & 99.96 & 58.78\\
5 & 1.00 & $10^5$ & $1.073\times10^{-3}$ & 1.32287 & 1.10670 & 100.00 & 58.10\\
6 & 0.49 & $10^5$ & $1.144\times10^{-4}$ & 1.29386 & 1.09946 & 95.35 & 56.70\\
6 & 1.00 & $10^5$ & $2.1474\times10^{-4}$ & 1.31167 & 1.10647 & 91.22 & 58.00\\
\midrule
2 & 1.00 & $10^6$ & 0.125232 & 1.61886 & 1.12129 & 96.80 & 74.06\\
4 & 1.00 & $10^6$ & $5.3495\times10^{-3}$ & 1.36416 & 1.10779 & 99.96 & 58.78\\
6 & 1.00 & $10^6$ & $2.1506\times10^{-4}$ & 1.31964 & 1.10647 & 100.00 & 58.00\\
12 & 1.00 & $10^6$ & $1.3769\times10^{-8}$ & 1.31544 & 1.10641 & 94.64 & 57.98\\
\bottomrule
\end{tabular}
\end{table*}

The complementary $10^6$-step data at $\theta=\pi$ quantify the finite-time sensitivity of the mean gains. At $d=2,4,6$, the absolute differences in $\ha{\eta_{S_E}}$ between $10^5$ and $10^6$ steps are below $3.1\times10^{-5}$, whereas those in $\ha{\eta_B}$ are approximately $0.00128$, $0.00441$, and $0.00798$, respectively. At $d=6$, the accumulation changes from $2.1474\times10^{-4}$ to $2.1506\times10^{-4}$. This supports the use of $10^5$ steps for the main comparison at these distances, but does not establish convergence for every phase or every state. In particular, the minimum ballistic ratio at $d=6$ changes from $0.99544$ to $1.00149$, so conclusions based on a strict threshold at unity are more sensitive than the mean gains.

The longer-time calculation at $d=12$ retains substantial mean enhancements, $\ha{\eta_{S_E}}=1.10641$ and $\ha{\eta_B}=1.31544$, despite an accumulation of only $1.3769\times10^{-8}$. Since $\overline{P}_d$ is independent of the initial coin state at $\theta=\pi$, the longer-time accumulation values at $d=4,6,12$ are consistent with an approximately $5^{-d}$ dependence (the products $5^d\ha{\overline{P}_d}$ are about $3.34$, $3.36$, and $3.36$). This is an empirical finite-time observation at selected distances, not an analytic scaling law. A substantial late-time occupation of the defective region is not a prerequisite for simultaneously enhancing the two mean observables.

\section{Initial-state dependence and robustness}\label{sec:robust}

The Haar-averaged results presented in the preceding section provide an overall characterization of the defect-induced enhancements, but do not identify the initial coin states that benefit most from them. In this section, we investigate the dependence of the observables on the initial coin state through equal-area maps of the Bloch sphere. We then derive the exact symmetry relations underlying the degeneracy and splitting of the optimal states and assess the robustness of simultaneous enhancements in ballistic spreading and coin-position entanglement for both types of defects.

\subsection{Equal-area maps and optimal initial states}\label{sec:maps}

\begin{figure*}[t]
\centering
\includegraphics[width=\textwidth]{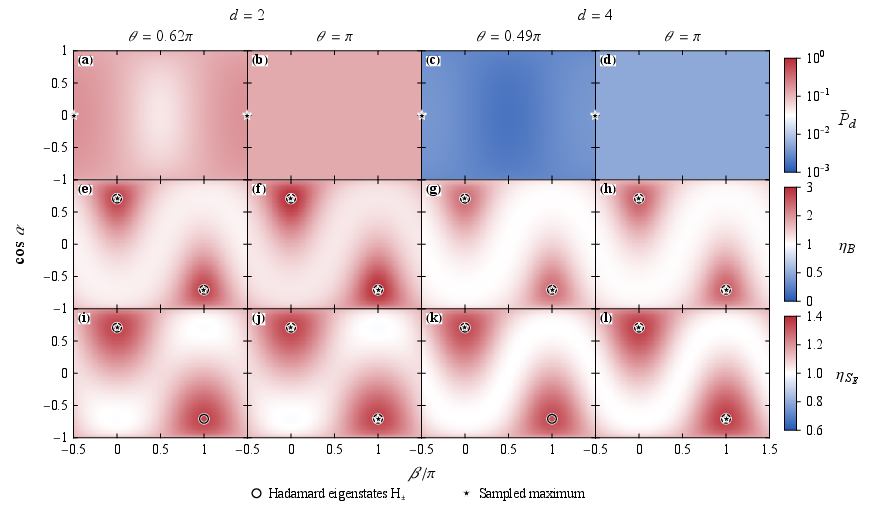}
\caption{Time-averaged accumulated probability $\overline{P}_d$ (top row), normalized ballistic spreading coefficient $\eta_B$ (middle row), and normalized coin-position entanglement $\eta_{S_E}$ (bottom row) as functions of the initial coin-state parameters $\beta/\pi$ and $\cos\alpha$ for symmetric relative-phase defects at $j=\pm d$. Columns from left to right correspond to $(d,\theta/\pi)=(2,0.62)$, $(2,1)$, $(4,0.49)$, and $(4,1)$. Each map comprises 20000 states sampled uniformly in area on the Bloch sphere, with the azimuth shown periodically in $[-0.5,1.5]$ in units of $\pi$. Color scales are shared within each row: logarithmic for $\overline{P}_d$ and linear by parts with white at unity for the two gain ratios. For the latter, blue and red indicate suppression and enhancement, respectively. Open circles in the middle and bottom rows indicate the Hadamard eigenstates $\ket{H_\pm}$. Filled stars indicate sampled maxima within a relative tolerance of $10^{-10}$; they are omitted for numerically constant maps or highly degenerate maxima. All quantities use temporal averages over the last $N_{\rm avg}=1000$ steps of walks with $t_f=10^5$.}
\label{Fig3}
\end{figure*}

The envelopes in Figs.~\ref{Fig1} and \ref{Fig2} do not identify the initial states producing the gains. Figure~\ref{Fig3} resolves this dependence for four configurations selected to compare the largest mean gains at $d=2$ with the lower-accumulation regimes at $d=4$. The coordinate $u=\cos\alpha$ is uniform in Haar measure, as is $\beta$; equal rectangular areas in these maps therefore represent equal fractions of the pure-state space. The azimuth is shifted periodically from $[0,2\pi)$ to $[-\pi/2,3\pi/2)$, placing both Hadamard eigenstates inside each panel. No state is added or removed by this shift. The color scales are shared across columns, so colors can be compared quantitatively for the same observable. The white midpoint of the probability scale has no reference-state meaning, whereas white denotes unity for both ratios. For $\eta_B$, the ranges below and above one have different numerical widths and are mapped separately and linearly to the two halves of the diverging palette.

The first row reveals the dependence on the $y$ component of the Bloch vector. At $\theta=\pi$ [panels (b) and (d)], $\overline{P}_d$ is independent of the initial state. For the other two configurations, the sampled maxima lie near $\ket{-y}=(\ket{\up}-i\ket{\down})/\sqrt2$, whose azimuth is on the periodic boundary. The stars appearing near a shared vertical boundary in this row belong to the nonconstant maps; no maximum is singled out in the constant maps. The exact form of the accumulation is derived below.

The middle and bottom rows reveal two regions of strong enhancement close to the eigenstates of the homogeneous Hadamard coin, $H\ket{H_\pm}=\pm\ket{H_\pm}$. Their Bloch vectors and coordinates are
\begin{align}
\bm r_{H_\pm}&=\pm(1,0,1)/\sqrt2,\nonumber\\
(\beta/\pi,u)_{H_+}&=(0,1/\sqrt2),\nonumber\\
(\beta/\pi,u)_{H_-}&=(1,-1/\sqrt2).\label{eq:Hstates}
\end{align}
The open circles mark these analytic positions, not states exactly included in the midpoint grid. The filled stars mark the sampled maxima of each observable. For a given panel with values $Q_i$, we identify all states satisfying $|Q_i-Q_{\max}|\le10^{-10}\max_i|Q_i|$ (with a numerical floor of $10^{-15}$ for the scale); stars are omitted for numerically constant panels or when more than 12 states satisfy this criterion. Neighboring stars may overlap at the plotted resolution.

For all eight gain maps, the maxima in the upper and lower $u$ hemispheres are located at $\alpha/\pi\simeq0.248695$ and $0.751305$, with $\beta/\pi$ within $0.005$ of 0 or 1, respectively (modulo 2). Their fidelities to the corresponding Hadamard eigenstates, $|\braket{H_\pm|\psi_C}|^2=(1+\bm r_{H_\pm}\cdot\bm r)/2$, are approximately $0.999965$. This independently identifies the closest sampled states as exceptionally favorable for both ratios, without claiming that the exact continuous optima coincide with the eigenstates. Equation~\eqref{eq:hadB} provides part of the explanation: the homogeneous asymptotic ballistic coefficient is minimized at these two eigenstates, where $B_{\HH}^{\infty}=c-2c^2$, so relatively large gains are possible even without maximizing the absolute defective-walk variance. The entropy ratio is likewise a relative measure, not an entropy in bits; values above unity do not violate the upper bound $S_E\le1$. The complementary $10^6$-step calculation at $d=2$ and $\theta=\pi$ illustrates both effects: at the sampled state near $H_+$, the homogeneous references are $\overline S_E(0)\simeq0.73594$ bits and $\overline B(0)\simeq0.12134$, whereas the defective values are approximately $0.99167$ bits and $0.35942$. Thus the large ratios reflect substantial absolute improvements as well as the relatively small reference values.

Panels (i) and (k) exhibit a small but resolved splitting of the entropy maxima in the two hemispheres. At $(d,\theta/\pi)=(2,0.62)$ the maxima are $1.3483689764$ and $1.3468890328$, and at $(4,0.49)$ they are $1.3354644573$ and $1.3347767344$. The differences are $1.480\times10^{-3}$ and $6.877\times10^{-4}$, respectively, so only the upper-hemisphere maxima receive stars. At $\pi$ [panels (j) and (l)], the corresponding differences are of order $3.3\times10^{-11}$. In all four ballistic maps the paired maxima agree to within $3.6\times10^{-15}$; the largest ballistic ratio, $2.9596353$, is found in panel (f). The difference between the symmetry of the entropy and ballistic maxima is explained by the exact transformations developed next.

\subsection{Symmetry properties and degeneracy of optimal initial states}\label{sec:symmetry}
Let $R_P\ket j=\ket{-j}$ and $\mathcal R=\sigma_y\otimes R_P$. Since $z_{-j}=z_j$, $\mathcal R S\mathcal R^\dagger=S$ and $\sigma_yH\sigma_y=-H$, the global-phase walk satisfies
\begin{equation}
\mathcal R U_G(\theta)\mathcal R^\dagger=-U_G(\theta).\label{eq:reflection}
\end{equation}
On the initial coin, $\sigma_y$ induces the Bloch-sphere rotation by $\pi$ around the $y$ axis,
\begin{equation}
\mathcal R_y\bm r=(-r_x,r_y,-r_z),\label{eq:Ry}
\end{equation}
which corresponds to $(\alpha,\beta)\mapsto(\pi-\alpha,\pi-\beta\bmod2\pi)$. Since the walker starts at the origin, Eq.~\eqref{eq:reflection} implies
\begin{equation}
P_G(j,t;\mathcal R_y\bm r)=P_G(-j,t;\bm r).\label{eq:reflectionP}
\end{equation}
By gauge equivalence, the same relation holds for $P_R$. Thus the accumulated probability, even moments, and variance are invariant, while odd position moments change sign. In particular, the temporal averages and the normalized ballistic coefficient obey
\begin{align}
\overline{P}_d(\mathcal R_y\bm r)&=\overline{P}_d(\bm r),\nonumber\\
\eta_B(\mathcal R_y\bm r)&=\eta_B(\bm r),\label{eq:Ryinv}
\end{align}
where the homogeneous reference has the same symmetry.

The symmetry also constrains the functional dependence on the initial state. Each position probability is affine in $\bm r$, since it is the expectation of an operator restricted to the two-dimensional initial-state space. Reflection in Eq.~\eqref{eq:reflectionP} therefore enforces the moment decompositions
\begin{align}
m_1(t;\bm r)&=A_x(t)r_x+A_z(t)r_z,\nonumber\\
m_2(t;\bm r)&=B_0(t)+B_y(t)r_y,\label{eq:momentsym}
\end{align}
with coefficients also dependent on $d$ and $\theta$. Consequently,
\begin{equation}
\sigma^2(t;\bm r)=B_0+B_yr_y-(A_xr_x+A_zr_z)^2.\label{eq:varsym}
\end{equation}
In particular, the unnormalized Haar-averaged ballistic coefficient follows exactly from $\ha{r_i}=0$ and $\ha{r_i r_j}=\delta_{ij}/3$:
\begin{equation}
\ha{B(t)}=\frac{B_0(t)-[A_x^2(t)+A_z^2(t)]/3}{t^2}.
\end{equation}
This identity applies also after temporal averaging, but it does not give the mean of the normalized ratio by simply dividing by the corresponding homogeneous mean. The variance is invariant under $\mathcal R_y$, but need not be invariant under the antipodal transformation $\mathcal T_A\bm r=-\bm r$. In fact, $\sigma^2(t;\bm r)-\sigma^2(t;-\bm r)=2B_yr_y$. The homogeneous walk is real and has $B_y=0$, so the normalized ratio inherits the rotation symmetry but not necessarily the antipodal one. This accounts for paired ballistic maxima even at phases where the full maps are not antipodally symmetric. The symmetry does not by itself determine their location.

For the accumulated probability, the same argument gives the stronger result
\begin{equation}
\overline{P}_d(\theta;\bm r)=a(\theta,d)+b(\theta,d)r_y,\label{eq:Plinear}
\end{equation}
where the coefficients depend on the averaging window. Its Haar mean is exactly $a$, also recovered by the discrete quadrature in Eq.~\eqref{eq:haargrid} because the sampled mean Bloch vector is zero. If $b\ne0$, its exact extrema are $a\pm|b|$, attained at $\ket{\pm y}$ (the ordering depends on the sign of $b$). The sampled extrema approximate these values since the grid does not contain those two states exactly.

Complex conjugation yields $U_{G,R}(\theta)^*=U_{G,R}(-\theta)$ in the coin-position basis. Let $\mathcal K\bm r=(r_x,-r_y,r_z)$. For all three observables, including the normalized ratios,
\begin{equation}
Q(\theta;\bm r)=Q(2\pi-\theta;\mathcal K\bm r).\label{eq:conj}
\end{equation}
The Haar measure and our midpoint grid are both invariant under $\mathcal K$. Therefore the means, pointwise envelopes, and fractions of states satisfying simultaneous gain criteria are identical at complementary phases. This justifies restricting the phase scan to $[0,\pi]$ without losing ensemble information. At $\theta=\pi$, conjugation is a symmetry at fixed phase, forcing $b=0$ in Eq.~\eqref{eq:Plinear} and $B_y=0$ in Eq.~\eqref{eq:momentsym}. It also combines with $\mathcal R_y$ to produce $\mathcal K\mathcal R_y=\mathcal T_A$, establishing antipodal symmetry for the accumulated probability, even position moments, and ballistic spreading at this phase, while odd position moments change sign.

For entanglement, the symmetry argument differs between the two walks. In the global-phase walk, $\mathcal R$ is a product of local unitaries on the coin and position subsystems; hence it preserves $S_E$ at every time. The nonproduct gauge transformation in Eq.~\eqref{eq:gauge} need not preserve this invariance for the relative-phase walk. This distinction can be made explicit using Eq.~\eqref{eq:gammagauge}. Write $z=e^{i\theta}$ and $L(t;\bm r)=\sum_{j=\pm d}a_j^G(t;\bm r)b_j^{G*}(t;\bm r)$. Under $\mathcal R_y$ the global-phase coin populations are interchanged, $\gamma_G\mapsto-\gamma_G^*$ and $L\mapsto-L^*$. The relative-phase coherence then satisfies
\begin{align}
\gamma_R(t;\mathcal R_y\bm r)+\gamma_R(t;\bm r)^*
 &=-2i\sin\theta\, L(t;\bm r)^*,\label{eq:cohsym}\\
\left|\gamma_R(t;\mathcal R_y\bm r)+\gamma_R(t;\bm r)^*\right|
 &\le |\sin\theta|\sum_{j=\pm d}P_G(j,t).\nonumber
\end{align}
Thus the relative-phase coherence need not transform as it would under a coin-only rotation; the difference is bounded by the occupation at the defect sites. This provides a mechanism for the entropy asymmetry and its potentially small magnitude, without requiring it to be nonzero for every state or every phase.

At $\theta=\pi$, $D(\pi)=\sigma_z$ at the defects, and
\begin{equation}
\sigma_y(\sigma_zH\sigma_z)\sigma_y=-\sigma_zH\sigma_z.
\end{equation}
Therefore Eq.~\eqref{eq:reflection} also holds with $U_R$ in place of $U_G$ at this phase. Equivalently, the right-hand side of Eq.~\eqref{eq:cohsym} vanishes. The corresponding local transformation preserves entanglement; the homogeneous reference is invariant as well. This proves the exact relation $\eta_{S_E}(\mathcal R_y\bm r;\pi)=\eta_{S_E}(\bm r;\pi)$. Since $C_R(\pi)$ is real, combining rotation and conjugation establishes the antipodal symmetry of $\eta_{S_E}$ for all initial coins at $\pi$, not merely for the six Cartesian directions.

\begin{table*}[t]
\caption{Maximum absolute differences $D_Q(\mathcal T_A)$ and $D_Q(\mathcal R_y)$ [Eq.~\eqref{eq:symdiff}] over the 20000 initial states for the four relative-phase configurations of Fig.~\ref{Fig3}. The same finite-time window is used throughout. Values near numerical precision are consistent with the exact symmetries derived in the text.}\label{tab:symmetry}
\centering
\begin{tabular}{rrcccccc}
\toprule
 & & \multicolumn{3}{c}{$D_Q(\mathcal T_A)$} & \multicolumn{3}{c}{$D_Q(\mathcal R_y)$}\\
\cmidrule(lr){3-5}\cmidrule(lr){6-8}
$d$ & $\theta/\pi$ & $\overline{P}_d$ & $\eta_B$ & $\eta_{S_E}$ & $\overline{P}_d$ & $\eta_B$ & $\eta_{S_E}$\\
\midrule
2 & 0.62 & $1.35\times10^{-1}$ & $4.09\times10^{-2}$ & $5.72\times10^{-3}$ & $2.65\times10^{-15}$ & $1.02\times10^{-14}$ & $2.58\times10^{-3}$\\
2 & 1.00 & $5.55\times10^{-17}$ & $1.02\times10^{-14}$ & $3.31\times10^{-11}$ & $2.78\times10^{-17}$ & $1.02\times10^{-14}$ & $3.31\times10^{-11}$\\
4 & 0.49 & $1.91\times10^{-3}$ & $9.25\times10^{-3}$ & $3.73\times10^{-3}$ & $1.70\times10^{-16}$ & $1.02\times10^{-14}$ & $7.12\times10^{-4}$\\
4 & 1.00 & 0 & $8.88\times10^{-15}$ & $3.34\times10^{-11}$ & 0 & $8.88\times10^{-15}$ & $3.34\times10^{-11}$\\
\bottomrule
\end{tabular}
\end{table*}

To test the symmetries across the complete grid rather than solely at the maxima, we evaluate
\begin{equation}
D_Q(\mathcal T)=\max_i|Q(\bm r_i)-Q(\mathcal T\bm r_i)|,\qquad
\mathcal T\in\{\mathcal T_A,\mathcal R_y\}.\label{eq:symdiff}
\end{equation}
The partner points are present in the grid exactly: $\mathcal T_A$ reverses $u$ and shifts $\beta$ by $\pi$, whereas $\mathcal R_y$ reverses $u$ and maps $\beta$ to $\pi-\beta$ modulo $2\pi$. Table~\ref{tab:symmetry} confirms that $\overline{P}_d$ and $\eta_B$ are rotation symmetric at all four tested configurations, but not generally antipodally symmetric. For entropy, both transformations produce finite differences at $0.49\pi$ and $0.62\pi$ and agree to within $3.4\times10^{-11}$ at $\pi$. The latter residuals are consistent with numerical errors, since the equalities are exact analytically. These tests explain the paired ballistic maxima and the selective splitting of entropy maxima in Fig.~\ref{Fig3}. In particular, $\mathcal R_y$ exchanges $\ket{H_+}$ and $\ket{H_-}$, but is not the antipodal transformation for a general state with $r_y\ne0$.

\subsection{Mean enhancements and simultaneous-gain robustness}\label{sec:joint}
A large mean gain and a broad upper envelope need not indicate uniform improvement, and the states maximizing the two ratios need not coincide. To quantify simultaneous enhancement, we define for each initial state
\begin{equation}
G(\theta,d;\bm r)=\min\{\eta_{S_E}(\bm r),\eta_B(\bm r)\}.\label{eq:Gopt}
\end{equation}
Then $G>1$ identifies simultaneous gains. Its average $\ha{G}$ is generally not the minimum of the two mean ratios. For a required common gain $\delta\ge0$, we define the Haar fraction
\begin{align}
F_\delta&=\int d\mu_{\rm Haar}\,\mathbf 1[G>1+\delta]\nonumber\\
&\simeq\frac{1}{N_q}\sum_{i=1}^{N_q}\mathbf 1[G_i>1+\delta].\label{eq:frac}
\end{align}
A probability constraint can be imposed by including $\mathbf 1[\overline{P}_{d,i}\le p_{\max}]$ in the integral and sum, yielding a joint fraction of the original ensemble rather than a conditional fraction. This provides a way of comparing spreading and entanglement subject to a retention budget without assuming a universal optimal configuration. The sampled minima provide a complementary worst-case diagnostic.

\begin{figure*}[t]
\centering
\includegraphics[width=\textwidth]{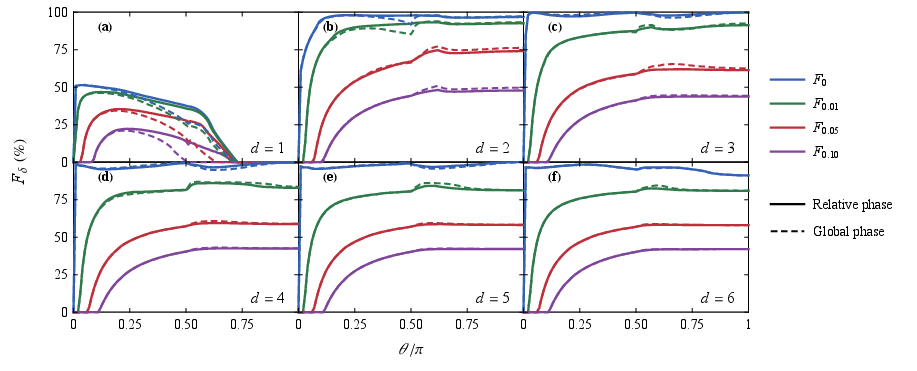}
\caption{Haar fractions $F_\delta$ of initial coin states exhibiting simultaneous enhancements in ballistic spreading and coin-position entanglement as functions of the defect phase $\theta/\pi$. Panels (a)--(f) correspond to defect distances $d=1,\ldots,6$, respectively. Blue, green, red, and purple curves correspond to $\delta=0$, $0.01$, $0.05$, and $0.10$, respectively. Solid and dashed lines represent relative- and global-phase defects, respectively. Each fraction is estimated from 20000 initial coin states sampled uniformly in area on the Bloch sphere and satisfying $\min(\eta_B,\eta_{S_E})>1+\delta$. All quantities are obtained using temporal averages over the last $N_{\rm avg}=1000$ steps of walks with $t_f=10^5$.}
\label{Fig4}
\end{figure*}

Figure~\ref{Fig4} shows the phase dependence of $F_\delta$ for $d=1,\ldots,6$ and four common gain thresholds, $\delta=0$, $0.01$, $0.05$, and $0.10$, for both defect models. By construction, these fractions satisfy $F_0\geq F_{0.01}\geq F_{0.05}\geq F_{0.10}$. The separation between the curves reveals how increasing the required gain restricts the fraction of favorable initial coin states.

For $d=1$ [panel (a)], simultaneous enhancements occur only over a restricted phase interval, and the fractions decrease substantially as the gain threshold increases. For relative-phase defects, the maximum values of $F_0$,
$F_{0.01}$, and $F_{0.05}$ are $51.38\%$, $46.76\%$, and $35.40\%$, respectively. The differences between the global- and relative-phase results are also pronounced at this distance, consistently with the entanglement differences observed in Fig.~\ref{Fig1}.

Increasing the distance to $d=2$ [panel (b)] considerably improves the robustness of simultaneous enhancements. Remarkably, the configuration $(d,\theta/\pi)=(2,0.62)$ maximizes all three fractions associated with nonzero gain thresholds, $F_{0.01}$, $F_{0.05}$, and $F_{0.10}$, for both defect types over the sampled distance--phase grid. For relative-phase defects, these fractions reach $93.31\%$, $74.69\%$, and $48.14\%$, respectively, with $F_0=97.64\%$. At $\theta=\pi$, $F_{0.01}=92.62\%$, $F_{0.05}=74.06\%$, and $F_0=96.78\%$. Thus, $0.62\pi$ yields slightly greater robustness at these thresholds despite the smaller mean ballistic gain. At the same optimal configuration $(d,\theta/\pi)=(2,0.62)$, the global-phase model yields $F_{0.01}=93.99\%$, $F_{0.05}=77.13\%$, and $F_{0.10}=50.86\%$, indicating a slightly greater robustness for simultaneous enhancements.

For larger distances [panels (c)--(f)], the fractions associated with positive gains remain high over broad phase intervals, whereas those associated with more demanding thresholds tend to decrease with distance. In particular, the maximum $F_{0.05}$ for relative-phase defects decreases from $74.69\%$ at $d=2$ to $58.28\%$ at $d=6$. The largest sampled common gain in the relative-phase scan, $G_{\max}\simeq1.35805$, occurs at $d=6$ and $\theta=\pi$. These results distinguish three aspects of performance: the prevalence of simultaneous enhancements, the fraction of states exhibiting substantial gains, and the largest attainable sampled individual gain. The configurations optimizing these quantities need not coincide.

The global- and relative-phase curves generally become closer as the defect distance increases, consistently with the decreasing differences in the normalized entanglement reported in Fig.~\ref{Fig1}. Since $\eta_B$ is identical in the two walks, any physical difference between their $F_\delta$ values originates exclusively from the state-resolved entanglement response. Nevertheless, the strict inequality in the definition of $F_\delta$ makes these fractions potentially sensitive to small differences in the normalized observables.

At $d=5$, the sampled phases in the interval $0.97\pi\leq\theta\leq\pi$ yield $F_0=100\%$ for relative-phase defects, whereas the corresponding interval for global-phase defects is $0.98\pi\leq\theta\leq\pi$. In the relative-phase case, however, the smallest common gains exceed unity by only $3$--$6\times10^{-6}$. For this model at $d=6$ and $\theta=\pi$, $F_0$ increases from $91.22\%$ to $100\%$ when $t_f$ is increased from $10^5$ to $10^6$, whereas $F_{0.05}=58.00\%$ at both evolution times to the reported precision. Hence, strict near-unity classifications are sensitive to finite-time effects. Neither a sampled fraction of one nor a positive 
sampled minimum is a proof of uniform improvement on the continuous Bloch sphere. A denser sampling near the worst-performing states and convergence checks with respect to the evolution time and averaging window would provide stronger numerical evidence, while a rigorous proof would require an analytical or certified numerical bound.

Finally, for $d=4$ and $\theta=0.49\pi$, a comparatively small accumulation ($2.779\times10^{-3}$) coexists with
$F_0=99.32\%$ and $F_{0.05}=57.10\%$. At $d=12$ and $\theta=\pi$ in the longer-time calculation, these fractions remain $94.64\%$ and $57.98\%$, despite the extremely small occupation of the defective region. Larger distances thus offer a substantial reduction of accumulation with only a modest change of the mean entropy gain, but not
a universal improvement in robustness at a prescribed nonzero threshold. These results favor distinguishing
mean performance, the minimum individual gain, and the fraction of initial states satisfying both gain requirements.

\section{Spectral analysis and asymptotic dynamics}\label{sec:spectral}

The preceding results reveal that probability accumulation near the defects can coexist with substantial enhancement
of ballistic spreading. To identify the physical mechanism underlying this enhancement, we formulate the spectral
problem for arbitrary defect phase at $d=2$ and focus on two configurations selected by the finite-time scan: $\theta=\pi$, which maximizes the Haar-averaged ballistic ratio, and $\theta=0.62\pi$, which maximizes the mean entanglement ratios and the fractions of states with simultaneous gains at the three nonzero thresholds in Sec.~\ref{sec:joint}. We characterize the localized spectral component, derive the asymptotic velocity distribution and its moments, and investigate the Airy scaling near the ballistic fronts. The velocity moments are evaluated in closed form at $\theta=\pi$, whereas at $\theta=0.62\pi$ the exact resolvent expressions are evaluated numerically. By virtue of the gauge equivalence established in Sec.~\ref{sec:gauge}, the global-phase model suffices for the analysis of position observables, although this equivalence does not generally extend to entanglement.

\subsection{Exact resolvent and localized states}\label{sec:spectral-resolvent}

Translation invariance of the homogeneous walk permits the Fourier transformation $\widetilde\Psi(k,t)=\sum_j e^{-ikj}\Psi(j,t)$, where $\Psi(j,t)=(a_j(t),b_j(t))^{\mathsf T}$. Setting $h=1/\sqrt2$, we have
\begin{equation}
 U_{\HH}(k)=\begin{pmatrix}e^{-ik}&0\\0&e^{ik}\end{pmatrix}H.
 \label{eq:spec-bulk}
\end{equation}
Its eigenvalues are $\lambda_+(k)=e^{-i\omega(k)}$ and $\lambda_-(k)=-e^{i\omega(k)}$, with $\omega(k)=\arcsin(h\sin k)$. The corresponding group velocities are
\begin{equation}
 v_\pm(k)=\pm\frac{\cos k}{\sqrt{1+\cos^2 k}},
 \qquad |v_\pm(k)|\leq h .
 \label{eq:spec-velocity}
\end{equation}
The ballistic coefficient therefore depends on the distribution of group velocities, rather than solely on their maximum value.

For arbitrary $\theta$ at $d=2$, introduce the phase contrast
$\gamma_\theta=e^{i\theta}-1$ and the projector
\begin{equation}
 \Pi_2=I_C\otimes\sum_{j=\pm2}\ket j\bra j,\qquad
 U_G=U_{\HH}(I+\gamma_\theta\Pi_2).
 \label{eq:spec-defect}
\end{equation}
The perturbation $U_G-U_{\HH}$ has finite rank. The essential spectrum is unchanged, but discrete eigenvalues can appear in its gaps and the weights of scattering states within the bulk bands can be modified \cite{richard}. The two walk operators have the same spectrum by Eq.~\eqref{eq:Ugauge}.

We introduce the homogeneous and defective Green matrices 
\begin{align}
 G_j(\zeta)&=\bra j(I-\zeta U_{\HH})^{-1}\ket0,\\
 F_j(\zeta)&=\bra j(I-\zeta U_G)^{-1}\ket0 ,
 \label{eq:spec-F}
\end{align}
which act on the initial coin space. Here $\zeta$ denotes a complex spectral parameter, distinct from the site-dependent phase $z_j$. The evaluation of $G_j$ is given in Appendix~\ref{app:spec-green}.
The resolvent identity gives
\begin{align}
 F_j={}&G_j+\gamma_\theta(G_{j+2}-\delta_{j,-2}I)F_{-2}
 \nonumber\\
 &+\gamma_\theta(G_{j-2}-\delta_{j,2}I)F_2 .
 \label{eq:spec-res-id}
\end{align}
The defect amplitudes are determined by a $4\times4$ matrix equation,
\begin{align}
 M_\theta(\zeta)\begin{pmatrix}F_{-2}\\ F_2\end{pmatrix}
 &=\begin{pmatrix}G_{-2}\\G_2\end{pmatrix},\\
 M_\theta(\zeta)&=\begin{pmatrix}
 A_\theta&-\gamma_\theta G_{-4}\\
 -\gamma_\theta G_4&A_\theta
 \end{pmatrix},
 \label{eq:spec-M}\\
 A_\theta&=I-\gamma_\theta(G_0-I).
 \nonumber
\end{align}
The Kronecker terms in Eq.~\eqref{eq:spec-res-id} are essential at the defect sites. Equations~\eqref{eq:spec-res-id} and \eqref{eq:spec-M} are exact for all phases at $d=2$.

In a spectral gap, let $\zeta=e^{i\varphi}$ and define the compressed homogeneous resolvent and its Hermitian imaginary part by
\begin{equation}
 \Gamma_2(\zeta)=\begin{pmatrix}G_0&G_{-4}\\G_4&G_0\end{pmatrix},
 \qquad Y_2=\frac{\Gamma_2-\Gamma_2^\dagger}{2i}.
\end{equation}
Unitarity implies $\Gamma_2+\Gamma_2^\dagger=I_4$ on the gaps. Thus the secular matrix is proportional to a Hermitian matrix,
\begin{equation}
 e^{-i\theta/2}M_\theta
 =\cos(\theta/2)I_4+2\sin(\theta/2)Y_2 .
 \label{eq:spec-hermitian-secular}
\end{equation}
The eigenvalues of $Y_2$ decrease with $\varphi$ within each gap, as follows from the negative derivative of the cotangent kernel in the homogeneous spectral representation. This permits the gap poles to be located by tracking
the ordered eigenvalues of Eq.~\eqref{eq:spec-hermitian-secular}.

For either phase, the poles $\zeta=\zeta_\ell$ in the gaps correspond to eigenvalues $\lambda_\ell=\zeta_\ell^{-1}$ of $U_G$. The associated spectral projectors from the origin are obtained as
\begin{equation}
 E_\ell(j,0)=\lim_{\zeta\to \zeta_\ell}(1-\zeta/\zeta_\ell)F_j(\zeta).
 \label{eq:spec-projector}
\end{equation}
The total bound weight for an initial coin $\ket{\psi_C}$ is
\begin{equation}
 p_b=\sum_\ell\bra{\psi_C}E_\ell(0,0)\ket{\psi_C}.
 \label{eq:spec-pb}
\end{equation}
The localized weight is not identical to probability accumulation between the defects, since localized states have tails outside $[-2,2]$. We evaluate the regional occupation through its infinite Ces\`aro time mean,
\begin{equation}
 P_{2,\mathrm{Ces}}^\infty
 \equiv\lim_{N_t\to\infty}\frac{1}{N_t}\sum_{t=0}^{N_t-1}P_2(t).
 \label{eq:spec-pces}
\end{equation}
The residue calculation of these two quantities is detailed in Appendix~\ref{app:spec-secular}.

At $\theta=\pi$, $\gamma_\pi=-2$ and the global-phase defects change $H$ into $-H$ at $j=\pm2$. Writing $M(\zeta)\equiv M_\pi(\zeta)$, the determinant reduces to a polynomial in the decaying homogeneous characteristic root $R=R(\zeta)$ [Eq.~\eqref{eq:spec-root}]:
\begin{align}
 \det M(\zeta)&=\frac{P(R^2)}{1+R^2},\label{eq:spec-det}\\
 P(s)&=4s^5+20s^4-16s^3+16s^2+9s+1,
 \label{eq:spec-P}
\end{align}
as shown in Appendix~\ref{app:spec-secular}. There are eight gap eigenvalues, four in each gap. The sums of the residues give
\begin{align}
 p_b&=0.1798967424\ldots,\\
 P_{2,\mathrm{Ces}}^\infty&=0.1252076708\ldots .
\end{align}
Both quantities are independent of the initial coin owing to the rotation--reflection and complex-conjugation symmetries. The complementary propagating weight is $1-p_b\simeq0.82010326$. The regional occupation agrees closely with $\ha{\overline{P}_2}\simeq0.12527$ in Figs.~\ref{Fig1} and \ref{Fig2} for $t_f=10^5$.

For $\theta=0.62\pi$, tracking the eigenvalues of Eq.~\eqref{eq:spec-hermitian-secular} gives four simple poles in the gap
$\pi/4<\varphi<3\pi/4$, at
\begin{align}
 \frac{\varphi_\ell}{\pi}\simeq{}&
 0.54400655,\ 0.56321195,\nonumber\\
 &0.72645396,\ 0.74996809 .
\end{align}
Parity gives the other four poles at $-\zeta_\ell$. The last pole lies very close to a band edge, with $|R(\zeta_\ell)|\simeq0.98594144$ and a spatial amplitude decay length $-1/\ln|R|\simeq70.6$ lattice sites. This length characterizes a localized eigenstate, not a temporal resonance lifetime. Evaluating the residues as in Eq.~\eqref{eq:spec-projector} gives the initial-state-dependent quantities
\begin{align}
 p_b(\bm r)&\simeq0.18285345-0.10470176r_y,\label{eq:spec-other-pb}\\
 P_{2,\mathrm{Ces}}^\infty(\bm r)
 &\simeq0.11467766-0.06763500r_y .
 \label{eq:spec-other-bound}
\end{align}
The localized and regional weights are now sensitive to $r_y$, consistent with the rotation symmetry but not with full antipodal symmetry. In particular, the localized weight ranges from approximately $0.07815$ to $0.28756$. The Haar-averaged regional weight $0.11468$ agrees closely with the late-time-window result $0.11466$ in Sec.~\ref{sec:phase}.

The two phases therefore retain similar Haar-averaged localized weights, although their localized states have different spatial profiles and initial-state dependencies. The infinite Ces\`aro mean and the finite temporal averages used in Sec.~\ref{sec:phase} should nevertheless be distinguished: distinct bound-state eigenphases dephase in the infinite Ces\`aro mean, whereas a fixed-length late-time window can retain oscillatory contributions.

\subsection{Asymptotic velocity distribution and ballistic enhancement}\label{sec:spectral-velocity}

Let $X_t$ denote the measured position after $t$ steps, and $\bm r=(r_x,r_y,r_z)$ the initial Bloch vector. The weak limit of $X_t/t$ separates into an atom at zero velocity and an absolutely continuous propagating component \cite{suzuki2016,richard},
\begin{equation}
 \nu_{\bm r}(dv)=p_b\delta_0(dv)+\rho_{\bm r}(v)\,dv,
 \label{eq:spec-measure}
\end{equation}
where $p_b$ and $\rho_{\bm r}$ may depend on the initial coin and $\int\rho_{\bm r}(v)dv=1-p_b$. The homogeneous Haar density is the Konno density \cite{konnoLimit},
\begin{equation}
 \rho_{\HH}(v)=\frac{1}{\pi(1-v^2)\sqrt{1-2v^2}},
 \qquad |v|<h .
 \label{eq:spec-konno}
\end{equation}

For arbitrary defect phase at $d=2$, the outgoing matrix derived in Appendix~\ref{app:spec-secular} is
\begin{equation}
 W_+(k)=I+\gamma_\theta(e^{2ik}F_{-2}+e^{-2ik}F_2),
 \label{eq:spec-generalW}
\end{equation}
where the Green matrices are evaluated on the interior
boundary at $\zeta=\lambda_+(k)^{-1}$ for $|k|<\pi/2$. The phase dependence of $W_+$ is left implicit.
Let
\begin{align}
 K_\theta(k)&=W_+^\dagger(k)\mathcal P_+(k)W_+(k),\\
 S_\theta(k)&=K_\theta(k)+K_\theta(-k),
\end{align}
with $\mathcal P_+$ given by Eq.~\eqref{eq:spec-bandproj}. Unlike at $\theta=\pi$, the two matrices entering $S_\theta$ are not generally related by complex conjugation. For positive velocities the continuous density is $\rho_{\HH}(v)\bra{\psi_C}S_\theta(k(v))\ket{\psi_C}$, and its negative-velocity counterpart follows by reflection.

At $\theta=\pi$, the general expression reduces to a closed state-resolved velocity density (Appendix~\ref{app:spec-moments}). With $u=v^2/(1-v^2)$ and
\begin{align}
 N(u)&=u(33+16u-32u^2),\label{eq:spec-N}\\
 D(u)&=1024u^5+1024u^4-1280u^3\nonumber\\
 &\quad-1280u^2+401u+400,
 \label{eq:spec-ND}
\end{align}
we obtain, for $0<|v|<h$,
\begin{align}
 \rho_{\bm r}(v)={}&\frac{\rho_{\HH}(v)}{D(u)}
 \big[N(u)+uv(r_x+r_z)\nonumber\\
 &+4u(8u^2-5)\operatorname{sgn}(v)(r_z-r_x)\big].
 \label{eq:spec-density}
\end{align}
The density at this phase vanishes outside $[-h,h]$ and tends to zero as $v\to0$. The atom in Eq.~\eqref{eq:spec-measure} is essential for normalization. The even part is independent of the initial coin, and the Haar-averaged continuous density is
\begin{equation}
 \ha{\rho_{\bm r}(v)}=\rho_{\HH}(v)\frac{N(u)}{D(u)} .
 \label{eq:spec-haardensity}
\end{equation}
The rational factor favors large but submaximal velocities, producing pronounced local peaks near $v=\pm0.6645$. Meanwhile, $N(1)/D(1)=1/17$ reduces the edge singularity coefficient at $|v|=h$. The maximum bulk velocity itself is unchanged. A pair of near-real complex roots of $D(u)$ accounts for the narrow enhancement of the rational factor. Relating these roots to dynamical resonances would require locating the relevant poles of the analytically continued resolvent, as in the resonance analysis of quantum walks with a different homogeneous background in Ref.~\cite{higuchi2024}.

\begin{figure}[t]
\centering
\includegraphics[width=\columnwidth]{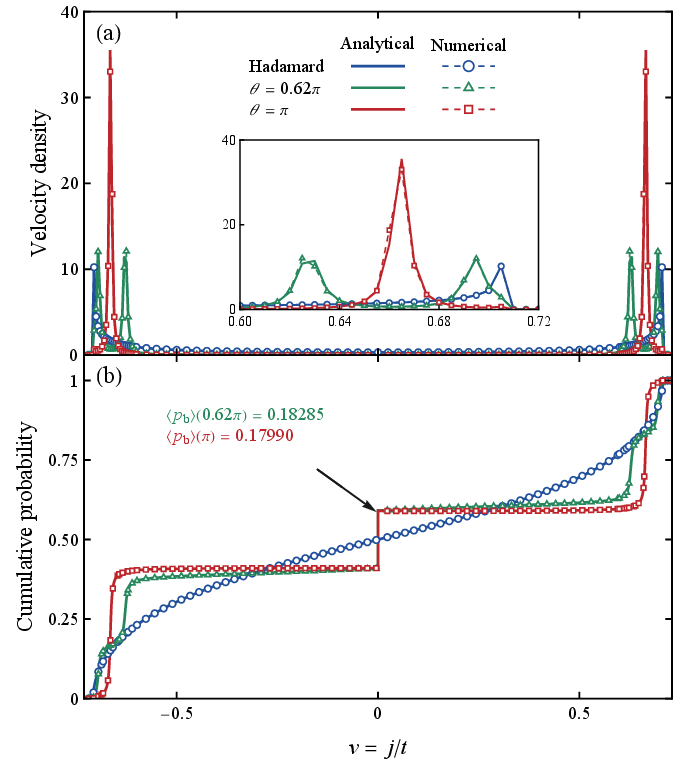}
\caption{Asymptotic velocity distributions for the homogeneous Hadamard walk (blue circles) and symmetric defects at $d=2$ with $\theta=0.62\pi$ (green triangles) and $\theta=\pi$ (red squares), as functions of $v=j/t$. (a) Continuous Haar-averaged velocity densities. Solid lines connect the analytical bin averages ($\Delta v=0.005$), whereas dashed lines and open markers represent direct numerical evolution at $t=10^5$ using the same bins. The inset resolves the positive-velocity peaks. The central numerical bin is omitted for the defective walks because it contains the localized contribution. (b) Cumulative probabilities of the full velocity distributions, including jumps of height $\ha{p_b}\simeq0.18285$ and $0.17990$ at $v=0$ for $\theta=0.62\pi$ and $\pi$, respectively. Solid lines and open markers denote the asymptotic and finite-time numerical results, respectively. Global- and relative-phase defects give identical position distributions.}
\label{Fig5}
\end{figure}

For $\theta=0.62\pi$, the continuous distribution is evaluated from Eq.~\eqref{eq:spec-generalW} without imposing complex-conjugation symmetry. Figure~\ref{Fig5}(a) compares the resulting Haar-averaged densities for both phases with the homogeneous walk and with direct numerical evolution at $t=10^5$. The inset reveals two submaximal peaks at positive velocities for $0.62\pi$, in contrast with the much sharper concentration near $v=0.665$ for $\pi$.
The probabilities of velocities in $0.65<|v|<0.70$ are $30.57\%$ at $0.62\pi$ and $75.34\%$ at $\pi$, compared with $21.98\%$ for the homogeneous walk. For $0.70<|v|\leq h$, the corresponding probabilities are $4.91\%$, $0.90\%$, and $12.69\%$. The cumulative distributions in Fig.~\ref{Fig5}(b) resolve the localized contributions through the jumps at $v=0$. The comparable Haar-averaged bound weights, $\ha{p_b}\simeq0.18285$ at $0.62\pi$ and $0.17990$ at $\pi$, show that the markedly different distributions of propagating weight are not simply a consequence of the total localized probability.

Because $|X_t|\leq t$, the weak limit also determines the first and second moments of $X_t/t$. The asymptotic ballistic coefficient is
\begin{align}
 B^\infty&=\int v^2\nu_{\bm r}(dv)
 -\left[\int v\nu_{\bm r}(dv)\right]^2\nonumber\\
 &=(1-p_b)\langle v^2\rangle_{\rm pr}
 -(1-p_b)^2\langle v\rangle_{\rm pr}^2 ,
 \label{eq:specB}
\end{align}
where the subscript $\mathrm{pr}$ denotes moments of the normalized propagating distribution. Hence $B^\infty\leq(1-p_b)/2$.

Writing $J=-i\sigma_y$, the velocity-moment matrices are
\begin{align}
 T_n={}&\frac1\pi\int_0^{\pi/2} v_+(k)^n
 \big[S_\theta(k)\nonumber\\
 &\hspace{16mm}+(-1)^n J S_\theta(k)J^\dagger\big]dk ,
 \label{eq:spec-other-T}
\end{align}
where $T_0$ is the weight operator of the continuous part of the velocity measure. For $n=1,2$ the atom at zero gives no contribution, and the total limiting moments are $\bra{\psi_C}T_n\ket{\psi_C}$. The reflection--rotation symmetry restricts the two matrices to the forms $T_1=a\sigma_x+b\sigma_z$ and $T_2=CI+C_y\sigma_y$, where the coefficients depend on $\theta$.

The moments of the full velocity measure therefore take the form
\begin{equation}
 \langle v\rangle=a r_x+b r_z,\qquad
 \langle v^2\rangle=C+C_y r_y ,
 \label{eq:spec-moments}
\end{equation}
and the asymptotic ballistic coefficient becomes
\begin{equation}
 B^\infty(\bm r)=C+C_y r_y-(a r_x+b r_z)^2 .
 \label{eq:spec-Binf}
\end{equation}
In particular, complex conjugation forces $C_y=0$ for $\theta=\pi$. Appendix~\ref{app:spec-moments} evaluates the remaining constants at this phase in terms of polynomial roots and elementary functions:

\begin{align}
 a&=0.0101555000457\ldots,\nonumber\\
 b&=0.0181344449527\ldots,\nonumber\\
 C&=0.3598526190195\ldots .
 \label{eq:spec-abc}
\end{align}

At $\theta=0.62\pi$, numerical evaluation of the exact
integrals yields
\begin{align}
 a&\simeq0.03952229,& b&\simeq0.02247669,\nonumber\\
 C&\simeq0.33444171,& C_y&\simeq0.00599763 .
 \label{eq:spec-other-coeff}
\end{align}
The coefficients converge to the displayed precision under quadrature refinement (800 and 1600 Gauss--Legendre nodes). The sum of the continuum weight matrix and the bound-state projectors restricted to the origin agrees with $I$ to better than $4\times10^{-13}$ in Frobenius norm, providing an independent normalization check. Direct propagation at $t=6000$, $20000$, and $10^5$ also approaches these spectral moments: the state-independent part of the second moment is approximately $0.33125$, $0.33348$, and $0.33425$, respectively, compared with $C=0.33444\ldots$.

The homogeneous walk has a second velocity moment $c=1-h$ and drift $c(r_x+r_z)$, giving Eq.~\eqref{eq:hadB}. For either phase, using $\ha{r_i}=0$ and
$\ha{r_i r_j}=\delta_{ij}/3$ gives the mean ballistic coefficient
$\ha{B^\infty}=C-(a^2+b^2)/3$. At $\theta=\pi$ this yields 
\begin{align}
 \ha{B_{\HH}^{\infty}}&=c-2c^2/3
 =0.2357022604\ldots,\nonumber\\
 \ha{B^\infty}&=C-(a^2+b^2)/3
 =0.3597086216\ldots .
 \label{eq:spec-meanB}
\end{align}
At $\theta=\pi$, the second velocity moment increases from $0.29289322$ to $0.35985262$, despite a localized weight of approximately $18\%$. At the same time, the Haar-averaged squared drift decreases from $0.05719096$ to $0.00014400$. Of the increase in the \emph{unnormalized} mean ballistic coefficient, approximately $54\%$ originates from the larger second moment and $46\%$ from the reduction of the squared drift.
The same two effects occur at $0.62\pi$, with a smaller increase in the Haar-averaged second moment and a slightly larger residual Haar mean squared drift than at $\pi$. These changes account for the different mean gains without a change in maximum bulk velocity.

For comparison with the individually normalized ratios in Eq.~\eqref{eq:etas}, define $\eta_B^\infty=B^\infty/
B_{\HH}^{\infty}$ for each initial coin. For either phase the linear contribution $C_y r_y$ vanishes in the Haar mean of the individual ratios, since $B_{\HH}^\infty$ is invariant under $r_y\mapsto-r_y$. The same closed Haar averaging formula, Eq.~\eqref{eq:spec-haarclosed}, consequently applies to both sets of coefficients. For $\theta=\pi$, it gives
\begin{equation}
 \ha{\eta_B^\infty}=1.6189965763\ldots .
 \label{eq:spec-etainf}
\end{equation}
This is the mean of individual ratios, not the ratio of the means in Eq.~\eqref{eq:spec-meanB}. The resulting asymptotic gain of approximately $61.90\%$ is close to the $61.76\%$ reported for $t_f=10^5$ in Sec.~\ref{sec:phase}. On the same $100\times200$ equal-area grid, the asymptotic formula gives $1.61900447$.
The small finite-grid difference is thus much less than the finite-time difference at $t_f=10^5$. For this configuration, the numerical transport enhancement is quantitatively explained by the exact asymptotic velocity moments.
At $\theta=0.62\pi$, we obtain $\ha{\eta_B^\infty}\simeq1.50164212$, close to the finite-time value $1.50078$ in Sec.~\ref{sec:phase}.

The exact asymptotic moments also allow us to establish whether ballistic enhancement occurs for every initial
pure coin state, rather than only for the sampled states considered in Sec.~\ref{sec:robust}.
At $\theta=\pi$, since $|\bm r|=1$, Eqs.~\eqref{eq:spec-Binf}
and \eqref{eq:hadB} imply
\begin{equation}
 B^\infty \geq C-a^2-b^2,
 \qquad
 B_{\HH}^{\infty}\leq c.
\end{equation}
Consequently, the asymptotic ballistic ratio satisfies
\begin{equation}
 \eta_B^\infty \geq
 \frac{C-a^2-b^2}{c}
 \simeq 1.22714.
 \label{eq:spec-lowerbound}
\end{equation}
Thus, for $d=2$ and $\theta=\pi$, the presence of the symmetric phase defects guarantees an asymptotic ballistic gain of at least $22.7\%$ for any initial pure coin state.

The exact extrema of $\eta_B^\infty$ over the continuous Bloch sphere can also be determined. Introducing the vectors
$\bm m=(a,0,b)^{\mathrm T}$ and
$\bm e=(1,0,1)^{\mathrm T}$,
the asymptotic ballistic ratio can be written as a generalized Rayleigh quotient,
\begin{equation}
 \eta_B^\infty(\bm r)=
 \frac{\bm r^{\mathrm T}M_{\rm D}\bm r}
      {\bm r^{\mathrm T}M_{\HH}\bm r},
 \label{eq:spec-rayleigh}
\end{equation}
where
\begin{align}
 M_{\rm D}&=C I_3-\bm m\bm m^{\mathrm T},\\
 M_{\HH}&=c I_3-c^2\bm e\bm e^{\mathrm T},
\end{align}
and $I_3$ is the three-dimensional identity matrix.
The eigenvalues of $M_{\HH}$ are $c$ (with multiplicity two)
and $c-2c^2$, both positive since $0<c<1/2$.
Hence, the minimum and maximum of Eq.~\eqref{eq:spec-rayleigh}
are given by the smallest and largest generalized eigenvalues of
\begin{equation}
 M_{\rm D}\bm r=\lambda M_{\HH}\bm r.
\end{equation}
Using the coefficients in Eq.~\eqref{eq:spec-abc},
we obtain
\begin{align}
 \min_{|\bm r|=1}\eta_B^\infty
 &=1.22850481\ldots,\nonumber\\
 \max_{|\bm r|=1}\eta_B^\infty
 &=2.96283767\ldots.
 \label{eq:spec-extrema}
\end{align}
Hence, the minimum and maximum asymptotic ballistic gains are approximately $22.85\%$ and $196.28\%$, respectively. These extrema are obtained over the continuous Bloch sphere and are independent of the resolution of the numerical state sampling.

At $\theta=0.62\pi$, the linear term in Eq.~\eqref{eq:spec-Binf} prevents a direct application of the three-dimensional generalized eigenvalue problem above. Nevertheless, the minimum over the entire Bloch sphere can be determined analytically in terms of the spectral coefficients. Putting $y=r_y$ and using $r_x^2+r_z^2=1-y^2$, we have
\begin{align}
 B^\infty-(C-C_y)
 &\geq (1+y)\big[C_y-(a^2+b^2)(1-y)\big].
\end{align}
The evaluated coefficients satisfy the strict inequality $C_y>2(a^2+b^2)$, with a margin of approximately $1.86\times10^{-3}$. Hence $B^\infty\ge C-C_y$. Since $B_{\HH}^\infty\le c$, and both bounds are
attained at $\bm r=(0,-1,0)$,
\begin{equation}
 \min_{|\bm r|=1}\eta_B^\infty
 =\frac{C-C_y}{c}\simeq1.12137823.
 \label{eq:spec-other-min}
\end{equation}
Thus the spectral evaluation and the analytic minimization indicate an asymptotic ballistic gain of at least $12.14\%$ for every pure initial coin at this phase. The minimum is not a sampled extremum; the inequality for the spectral coefficients is verified by converged numerical quadrature rather than certified interval bounds.

For completeness, the maximum can be computed by fixing $y$ and optimizing the generalized Rayleigh quotient on
the circle $r_x^2+r_z^2=1-y^2$. With $p=(a+b)/\sqrt2$, $q_v=(a-b)/\sqrt2$, and $\bm m_2=(p,q_v)^{\mathsf T}$, the relevant two-dimensional matrices in the axes $(r_x+r_z)/\sqrt2$ and $(r_x-r_z)/\sqrt2$ are
\begin{align}
 L_{\rm D}(y)&=(C+C_y y)I
 -(1-y^2)\bm m_2\bm m_2^{\mathsf T},\\
 L_{\HH}(y)&=cI-2c^2(1-y^2)\operatorname{diag}(1,0).
\end{align}
Numerical optimization of the larger generalized eigenvalue over $-1\leq y\leq1$ yields a maximum ratio of approximately $2.74100416$ at $y\simeq0.00640$. The two optimal states at this $y$ are related by the rotation symmetry of Sec.~\ref{sec:symmetry}.

These results complement Sec.~\ref{sec:robust}: the closed spectral solution establishes a uniformly positive asymptotic ballistic gain at $\theta=\pi$, and the spectral evaluation with analytic minimization provides strong evidence for the same property at $0.62\pi$. In neither case does enhancement of the asymptotic variance alone imply enhancement of the entanglement or simultaneous improvement of both observables. By gauge equivalence the transport conclusions apply to both types of defects.

\subsection{Airy scaling near the ballistic fronts}\label{sec:spectral-airy}

The weak limit describes position on the scale $j\sim t$, but does not resolve the shape of the fronts near $j=\pm ht$. Near the right front, define
\begin{equation}
 \xi_t=\frac{j-ht}{t^{1/3}},\qquad \kappa=(4\sqrt2)^{1/3}.
 \label{eq:spec-frontcoord}
\end{equation}
At $j/t=h$, the phase associated with the positive-velocity band has a degenerate stationary point at $k=0$, with
\begin{equation}
 \omega(k)=hk-\frac{k^3}{12\sqrt2}+O(k^5).
 \label{eq:spec-cubic}
\end{equation}
The corresponding point at $k=\pi$ in the other band supplies the lattice parity factor. As in the homogeneous asymptotics of Sunada and Tate~\cite{sunada}, the cubic term gives a front width of order $t^{1/3}$ and an Airy amplitude of order $t^{-1/3}$. The defects modify the spectral amplitude at the stationary point without changing the bulk cubic dispersion. The $t^{-1/3}$ amplitude scaling is also consistent with dispersive estimates for position-dependent quantum walks \cite{maeda2022}. Here, the modification of the leading Airy intensity by the defect phase is obtained explicitly.

Appendix~\ref{app:spec-airy} derives the leading profile from the outgoing amplitude in Eq.~\eqref{eq:spec-generalW}. At the right stationary point $k=0$, evaluating the $4\times4$ system in Eq.~\eqref{eq:spec-M} and taking the trace of $K_\theta(0)$ gives the closed intensity
factor $\mathcal A(\theta)\equiv\mathcal A(\theta,d=2)$:
\begin{equation}
 \mathcal A(\theta)
 =\frac{1+4s_\theta^2}{1+8s_\theta^2(2s_\theta-1)^2},
 \quad s_\theta=1-\cos\theta.
 \label{eq:spec-front-general}
\end{equation}
Here $\mathcal A(\theta)=\Tr K_\theta(0)$ is the ratio of the leading Haar-averaged intensities of the defective and
homogeneous walks:
\begin{equation}
 \ha{P(j,t)}=
 \frac{2\kappa^2\mathcal A(\theta)}{t^{2/3}}
 \operatorname{Ai}^2(\kappa\xi_t)+O(t^{-1})
 \label{eq:spec-airy-general}
\end{equation}
for the accessible sites ($j+t$ even) near the front, with bounded $\xi_t$. The expression is an expansion at fixed phase, not a uniform estimate as the phase approaches a spectral threshold. The left front follows by reflection and Haar invariance. The intensity factor compares leading intensities, not pointwise probability ratios at Airy zeros. For a specified pure initial coin, the matrix amplitude in Appendix~\ref{app:spec-airy} must be retained.
Equation~\eqref{eq:spec-front-general} recovers $\mathcal A(0)=1$ and $\mathcal A(\pi)=1/17$, and gives $\mathcal A(0.62\pi)\simeq0.18393990$.

Interestingly, the defects can also enhance the leading front intensity at other phases. For example, Eq.~\eqref{eq:spec-front-general} gives $\mathcal A(\pi/3)=2$, corresponding to twice the leading Haar-averaged intensity of the homogeneous walk. Thus, the defect phase controls the front intensity without modifying the bulk limiting velocity or the Airy scaling exponents.

\begin{figure}[h]
\centering
\includegraphics[width=0.96\columnwidth]{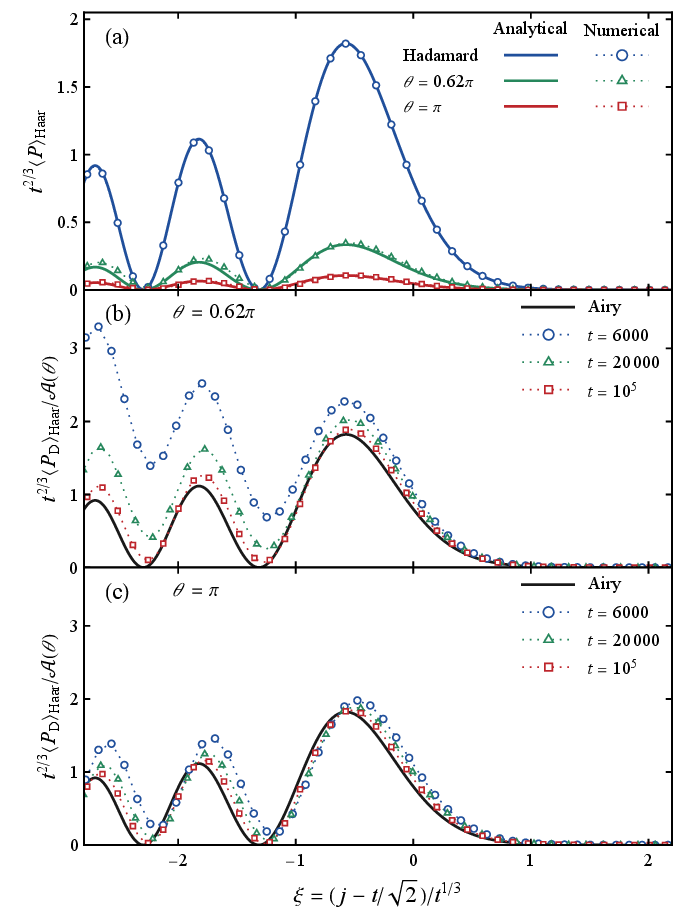}
\caption{Airy scaling near the right ballistic front of the homogeneous Hadamard walk and the symmetric defects at $d=2$, as a function of $\xi=(j-t/\sqrt{2})/t^{1/3}$. (a) Haar-averaged scaled position probabilities $t^{2/3}\ha{P}$ for the homogeneous walk (blue circles), $\theta=0.62\pi$ (green triangles), and $\theta=\pi$ (red squares). Solid curves denote the respective leading Airy profiles and open markers the numerical results at $t=10^5$. (b), (c) Defective-walk probabilities rescaled by the analytical intensity factor, $t^{2/3}\ha{P_D}/\mathcal A(\theta)$, for $\theta=0.62\pi$ and $\theta=\pi$, respectively. Here $P_D$ denotes the local position probability for the corresponding defective walk. The times $t=6000$, $20000$, and $10^5$ are indicated by blue circles, green triangles, and red squares. The solid black curve is the common limiting profile $2\kappa^2\operatorname{Ai}^2(\kappa\xi)$. Dotted lines guide the eye between numerical points. Only accessible lattice sites are shown; numerical markers are thinned at larger times for clarity. The left-front Haar-averaged profiles follow by reflection.}
\label{Fig6}
\end{figure}

At $\theta=\pi$, the outgoing matrix has the particularly simple form
\begin{equation}
 W_+(1,\sqrt2)=\frac1{17}
 \begin{pmatrix}-3&2\sqrt2\\-2\sqrt2&-3\end{pmatrix},
 \qquad W_+W_+^\dagger=\frac{I}{17}.
 \label{eq:spec-Wfront}
\end{equation}
Equation~\eqref{eq:spec-airy-general} reduces to
\begin{equation}
 \ha{P(j,t)}=\frac{2\kappa^2}{17t^{2/3}}
 \operatorname{Ai}^2(\kappa\xi_t)+O(t^{-1}).
 \label{eq:spec-airy}
\end{equation}
Figure~\ref{Fig6} compares the leading Airy profiles at both defect phases with the homogeneous result and the scaled probabilities from direct numerical evolution.

The suppression of the front intensity is clearly visible in Fig.~\ref{Fig6}(a), where the three walks are compared at $t=10^5$. Dividing the defective-walk intensities by $\mathcal A(\theta)$, as shown in Figs.~\ref{Fig6}(b) and \ref{Fig6}(c), reveals convergence toward the same homogeneous Airy profile, albeit more slowly at $0.62\pi$. At the accessible lattice site closest to the first Airy maximum, the defective-to-homogeneous probability ratios at $t=6000$, $20000$, and $10^5$ are approximately $0.231375$, $0.203869$, and $0.190587$ for $0.62\pi$, and $0.061700$, $0.059481$, and $0.059179$ for $\pi$, respectively. The relative deviations from the limiting values $\mathcal A(0.62\pi)\simeq0.183940$ and $\mathcal A(\pi)=1/17\simeq0.058824$ at $t=10^5$ are approximately $3.61\%$ and $0.60\%$, respectively. The finite evolution time is therefore more consequential for the front-amplitude comparison at $0.62\pi$ than for the Haar-averaged ballistic ratio. The front-width exponent and the leading intensity scaling exponent are unchanged at both phases; only the spectral amplitude is modified.

\begin{table}[t]
 \caption{Spectral comparison at $d=2$ for the two phases selected by the mean entanglement and ballistic gains. All quantities refer to asymptotic dynamics. The extrema of $\eta_B^\infty$ are taken over the continuous Bloch sphere, with numerical evaluation of the spectral coefficients at $0.62\pi$. The intensity factor $\mathcal A(\theta)$ refers to the leading Haar-averaged Airy profiles.}
 \label{tab:spec-comparison}
 \begin{ruledtabular}
 \begin{tabular}{lcc}
 Quantity & $\theta=0.62\pi$ & $\theta=\pi$\\
 \hline
 $\ha{p_b}$ & 0.182853 & 0.179897\\
 $\ha{P_{2,\mathrm{Ces}}^\infty}$ & 0.114678 & 0.125208\\
 $\min\eta_B^\infty$ & 1.121378 & 1.228505\\
 $\ha{\eta_B^\infty}$ & 1.501642 & 1.618997\\
 $\max\eta_B^\infty$ & 2.741004 & 2.962838\\
 $\mathcal A(\theta)$ & 0.183940 & $1/17$\\
 \end{tabular}
 \end{ruledtabular}
\end{table}

Table~\ref{tab:spec-comparison} summarizes the spectral analysis at $d=2$. The two phases have comparable Haar-averaged bound weights, yet substantially different distributions of propagating weight. Although both phases enhance ballistic spreading, their leading front intensities are suppressed, more strongly at $\pi$ than at $0.62\pi$. The greater ballistic gain at $\pi$ is thus explained by the concentration of propagating weight at large submaximal velocities and the suppression of the drift, not by an enhanced maximum propagation speed or a stronger ballistic front.

\section{Conclusions}\label{sec:conclusion}

We have considered discrete-time quantum walks on a Hadamard lattice with two identical static phase defects at $j=\pm d$, focusing on their ability to enhance ballistic spreading and coin-position entanglement while limiting probability accumulation. An exact position-dependent unitary transformation connects the global- and relative-phase implementations. For an initial state at the nondefective origin, this equivalence preserves the full position distribution at every time but not generally the coin-position entanglement, due to a phase-dependent contribution to the reduced coin coherence at the defect sites.

Using an equal-area Haar quadrature of 20000 pure initial coin states and averages of individually normalized ratios, we have characterized the phase and distance dependence at $t_f=10^5$ over six distances and 101 phases. The strongest suppression occurs at $d=1$ near $\pi$, and at this shortest distance the mean entanglement ratios of the two models can differ by up to $0.12554$. For $2\le d\le6$, both Haar-averaged ratios exceed unity at all nonzero sampled phases for both defect types, and the difference between the mean entropy ratios becomes progressively smaller. The largest mean ballistic gain ($61.76\%$) occurs at $d=2$ and $\theta=\pi$, whereas the largest mean entropy gains ($12.22\%$ for relative-phase defects and $12.69\%$ for global-phase defects) occur at $d=2$ and $\theta=0.62\pi$. Increasing the distance reduces accumulation considerably while maintaining substantial mean enhancements. At $\theta=\pi$, complementary $10^6$-step data for relative-phase defects at $d=12$ yield mean enhancements of $31.54\%$ in ballistic spreading and $10.64\%$ in entanglement, with an accumulated probability of only $1.38\times10^{-8}$.

The relative-phase equal-area maps identify the regions near the Hadamard eigenstates as especially favorable for the two normalized gains. Reflection combined with a coin rotation by $\pi$ about the Bloch $y$ axis establishes exact paired-state symmetries for the position observables at arbitrary phase. This accounts for the paired ballistic maxima even when antipodal symmetry is absent. In contrast, the relative-phase coin can break the entanglement rotation symmetry; at $\theta=\pi$ it is recovered, and conjugation restores full antipodal symmetry. The analytic relations and state-resolved tests distinguish these exact symmetry properties from the numerical identification of optimal initial states.

The fraction of initial coins with simultaneous gains provides information beyond the two separate means and extrema. At $d=2$ and $\theta=0.62\pi$, $74.69\%$ and $77.13\%$ of the sampled states exhibit improvements exceeding $5\%$ in both observables for relative- and global-phase defects, respectively. The same configuration maximizes the sampled fractions of initial states with simultaneous gains exceeding $1\%$, $5\%$, and $10\%$ for both models. Larger defect distances can substantially reduce accumulation and favor nearly universal, but potentially much smaller, gains. In particular, classifications close to unity can be sensitive to the finite evolution time even when the mean gains and fractions at nonzero thresholds are stable.

The phase and distance scans are finite-time results on a discrete parameter and state grid. They do not establish continuous-parameter global optima, uniform simultaneous enhancement of spreading and entanglement over all pure states, or infinite-time convergence for every configuration. For $d=2$ and $\theta=\pi$, however, the exact spectral calculation establishes asymptotic ballistic enhancement for every pure initial coin state, with gains ranging from approximately $22.85\%$ to $196.28\%$ and a Haar-averaged gain of $61.90\%$. The enhancement arises from the redistribution of propagating weight toward large submaximal velocities and a reduction of the drift, despite partial localization and suppressed leading front intensities. At $\theta=0.62\pi$, the exact resolvent with numerical evaluation of the velocity moments yields a mean asymptotic gain of $50.16\%$ and, by analytic minimization, a minimum gain of approximately $12.14\%$ over the continuous Bloch sphere. The localized weight at this phase depends on the initial coin, and the leading Haar-averaged Airy intensity is approximately $18.39\%$ of the homogeneous value, compared with $1/17$ at $\pi$. Neither spectral result establishes uniform entanglement enhancement. Extending the spectral analysis to additional phases and distances, determining asymptotic entanglement, and refining the finite-time robustness tests remain directions for further investigation. More generally, symmetric phase arrangements offer deterministic control of the entangling and spreading properties of a walk without changing its homogeneous bulk dispersion. Extensions to higher dimensions are of interest, where closed paths may prevent a straightforward generalization of the one-dimensional gauge equivalence.

\begin{acknowledgments}
R. Vieira acknowledges support from the Fundação de Amparo à Pesquisa e Inovação do Estado de Santa Catarina (FAPESC), Edital 25/2025. This work was supported by the National Institute of Science and Technology for Applied Quantum Computing (INCT-CQA) under Process No. \mbox{408884/2024-0}. Computational resources were provided by the Centro Nacional de Processamento de Alto Desempenho em São Paulo (CENAPAD-SP).
\end{acknowledgments}

\section*{Data Availability}

The data and numerical codes supporting the findings of this study are available from the corresponding author upon reasonable request.

\section*{Conflicts of Interest}

The authors declare no conflict of interest.

\section*{AI Use Disclosure}

Selected numerical results were cross-checked using independent numerical implementations and analytical benchmarks. ChatGPT (OpenAI, GPT-6.2) was used to assist in manuscript preparation and revision, mathematical derivations, consistency checks and their interpretation, and the development of numerical and graphical processing routines. The authors directed the use of these tools, reviewed and validated the resulting material, and take full responsibility for the scientific content and conclusions of the manuscript.

\renewcommand{\appendixname}{APPENDIX}
\appendix

\section{Derivation of the homogeneous Green's function} \label{app:spec-green}

For $|\zeta|<1$, Fourier inversion of Eq.~\eqref{eq:spec-bulk} gives the coin-space matrix
\begin{align}
 G_j(\zeta)&=\int_{-\pi}^{\pi}\frac{dk}{2\pi}
 \frac{e^{ikj}}{1-\zeta^2+q(e^{ik}-e^{-ik})}\nonumber\\
 &\quad\times
 \begin{pmatrix}1+qe^{ik}&qe^{-ik}\\qe^{ik}&1-qe^{-ik}\end{pmatrix},
 \qquad q=\zeta h .
 \label{eq:spec-Gfourier}
\end{align}
Let $g_j$ denote the scalar Fourier integral with the same denominator and numerator $e^{ikj}$. On setting $w=e^{ik}$, the denominator multiplied by $w$ is $q w^2+(1-\zeta^2)w-q$. Its two roots are $R$ and $-1/R$, with
\begin{equation}
 R(\zeta)=\frac{2q}{1-\zeta^2+\sqrt{1+\zeta^4}},
 \label{eq:spec-root}
\end{equation}
where the analytic square root equals one at $\zeta=0$. The inside root satisfies $|R|<1$ for $|\zeta|<1$. For $j\geq0$, the contour representation is
\begin{equation}
 g_j=\frac1{2\pi i}\oint_{|w|=1}
 \frac{w^j\,dw}{q(w-R)(w+1/R)} .
\end{equation}
Taking its residue gives $g_j=g_0R^j$, with $g_0=[q(R+R^{-1})]^{-1}$. For negative $j$, substituting $k\mapsto-k$ gives the other spatial branch. Thus
\begin{equation}
 g_j(\zeta)=\frac{1}{\sqrt{1+\zeta^4}}
 \begin{cases}
 R^j,&j\geq0,\\
 (-R)^{-j},&j<0,
 \end{cases}
 \label{eq:spec-scalar}
\end{equation}
and the shifts of the scalar kernel in Eq.~\eqref{eq:spec-Gfourier} give
\begin{equation}
 G_j=\begin{pmatrix}
 g_j+qg_{j+1}&qg_{j-1}\\
 qg_{j+1}&g_j-qg_{j-1}
 \end{pmatrix}.
 \label{eq:spec-Gclosed}
\end{equation}
The apparent singularity at $\zeta=0$ is removable. For $|\zeta|>1$, the same residue construction applies using the decaying root $|R|<1$ and $g_0=[q(R+R^{-1})]^{-1}$, rather than continuing the interior square-root branch through the bulk spectrum.

\section{Secular equation and bound-state projectors}\label{app:spec-secular}

Write $\mathcal R_0=(I-\zeta U_{\HH})^{-1}$ and $\mathcal R_G=(I-\zeta U_G)^{-1}$. From Eq.~\eqref{eq:spec-defect},
\begin{equation}
 \mathcal R_G=\mathcal R_0+
 \gamma_\theta(\mathcal R_0-I)\Pi_2\mathcal R_G .
 \label{eq:spec-operator-res}
\end{equation}
Taking its $(j,0)$ matrix element yields Eq.~\eqref{eq:spec-res-id}. For $j>2$, the geometric dependence of the homogeneous Green matrix gives
\begin{align}
 F_j&=G_j W_+,\nonumber\\
 W_+&=I+\gamma_\theta(R^2 F_{-2}+R^{-2}F_2).
 \label{eq:spec-W}
\end{align}
This outgoing matrix will also be used in the continuum analysis.

For the determinant, use the auxiliary variables $r=R(\zeta)$, $x=\sqrt2/\zeta$, and $m=r/(1+r^2)$; $r$ here is a scalar characteristic root, not the Bloch vector $\bm r$. The characteristic equation implies
\begin{equation}
 x^2-(r^{-1}-r)x-2=0.
 \label{eq:spec-quadratic}
\end{equation}
Equation~\eqref{eq:spec-Gclosed} becomes
\begin{align}
 G_0&=m\begin{pmatrix}x+r&-r\\r&x+r\end{pmatrix},\\
 \Omega_+&=m\begin{pmatrix}x+r&r^{-1}\\r&x-r^{-1}\end{pmatrix},\\
 \Omega_-&=m\begin{pmatrix}x-r^{-1}&-r\\-r^{-1}&x+r\end{pmatrix},
\end{align}
where $G_n=r^n\Omega_+$ and $G_{-n}=(-r)^n\Omega_-$ for $n>0$. Introduce
\begin{equation}
 J=\begin{pmatrix}0&-1\\1&0\end{pmatrix},\quad
 A_\theta=I-\gamma_\theta(G_0-I),\quad
 L_\theta=-\gamma_\theta G_{-4}.
\end{equation}
Using $JG_0J^{-1}=G_0$ and $JG_{-4}J^{-1}=G_4$, the block matrix $M_\theta$ separates into two sectors with $F_2^{(\epsilon)}=\epsilon iJ F_{-2}^{(\epsilon)}$, $\epsilon=\pm1$. Their solutions are
\begin{equation}
 F_{-2}^{(\epsilon)}=(A_\theta+\epsilon iL_\theta J)^{-1}
 \frac{G_{-2}+\epsilon iJ G_2}{2},
 \label{eq:spec-sectors}
\end{equation}
and $F_{\pm2}=\sum_\epsilon F_{\pm2}^{(\epsilon)}$. These equations are valid for arbitrary $\theta$ at $d=2$. At $\theta=\pi$, write $A=A_\pi=2G_0-I$ and $L=L_\pi=2G_{-4}$. Reducing powers of $x$ by Eq.~\eqref{eq:spec-quadratic},
the determinants of the two blocks are
\begin{align}
 \det(A+\epsilon iLJ)
 &=\frac{1+5r^2+\epsilon i\,Q}{1+r^2},\\
 Q&=2r^6+4r^5x-2r^4 .
\end{align}
Multiplying them and again using Eq.~\eqref{eq:spec-quadratic} gives the determinant in Eq.~\eqref{eq:spec-det}, with the polynomial defined in Eq.~\eqref{eq:spec-P}.

For $\theta=\pi$, an explicit expression for the outgoing matrix is useful for the continuum calculation. With $s=r^2$ and $y=rx$, write $W_+(r,x)=\mathcal W(s,y)/P(s)$. Substitution of Eq.~\eqref{eq:spec-sectors} into Eq.~\eqref{eq:spec-W} gives the entries
\begin{align}
 \mathcal W_{11}&=28s^4-24s^3-14s^2+3s+1
                 -y\,Q_1(s),\nonumber\\
 \mathcal W_{12}&=2[-6s^4+5s^3-4s^2+4s+1\nonumber\\
 &\qquad+y(2s^4+10s^2-8s-2)],\nonumber\\
 \mathcal W_{21}&=-2s[6s^4-4s^3+4s^2-5s-1\nonumber\\
 &\qquad+y(10s^3-8s^2)],\nonumber\\
 \mathcal W_{22}&=4s^5-8s^4-26s^3+24s^2+s-1\nonumber\\          &\qquad+y\,Q_1(s),\label{eq:spec-Wentries}\\
 Q_1(s)&=8s^4-8s^3-10s^2+8s+2 .
 \label{eq:spec-Wpoly}
\end{align}
In particular, $W_+(-r,-x)=W_+(r,x)$. Here $P(s)$ is the secular polynomial in Eq.~\eqref{eq:spec-P}.

In the upper gap of $\zeta$, $\pi/4<\arg \zeta<3\pi/4$, the physical root is $r=i\sqrt{-s}$ with $-1<s<-(3-2\sqrt2)$.
Real-root isolation of $P$ (e.g., by Sturm's theorem) gives exactly two admissible roots,
\begin{align}
 s_1&=-0.207792665966767\ldots,\nonumber\\
 s_2&=-0.194552377782253\ldots .
\end{align}
For each root, the two solutions of the quadratic relation are
\begin{equation}
 x=\frac{r^{-1}-r\pm\sqrt{(r^{-1}-r)^2+8}}{2},
 \qquad \zeta=\sqrt2/x .
\end{equation}
Both give simple poles on the unit circle in the upper gap. Parity gives four partners in the lower gap, which at $\theta=\pi$ are also related to the upper-gap poles by complex conjugation. The remaining real root of $P$ is inadmissible. Moreover, $\gcd(P(s),s^5P(1/s))=1$, so $P$ has no roots on the unit circle. More generally, for the phased Hadamard coin, in the interiors of the bands the homogeneous solutions are oscillatory; at the thresholds they are oscillatory or polynomial. Neither gives a square-summable tail. A nonzero compactly supported eigenstate is excluded by invertibility of the spatial transfer recurrence, since the local Hadamard-type coin diagonal entries are nonzero. The defect Green function is meromorphic in the algebraic homogeneous kernel; its local spectral measure is absolutely continuous in the bands, except for the integrable edge singularities, with atoms only at the gap poles. In particular, no additional singular continuous contribution arises from this finite defect configuration.

For general phase, Eq.~\eqref{eq:spec-hermitian-secular} follows by writing $M_\theta=I_4-\gamma_\theta(\Gamma_2-I_4)$. In the spectral resolution of the homogeneous unitary, the imaginary part of $[1-e^{i(\varphi+\arg\lambda)}]^{-1}$ is $\tfrac12\cot[(\varphi+\arg\lambda)/2]$ for $\zeta=e^{i\varphi}$ in the gaps. Its derivative is strictly negative. Compression to the four-dimensional defect subspace therefore yields a strictly decreasing Hermitian family $Y_2(\varphi)$ in each gap, allowing the zeros of the ordered eigenvalues to be tracked without a complex root search. For $0.62\pi$, the four upper-gap roots reported in Sec.~\ref{sec:spectral-resolvent} are distinct and the opposite gap is obtained by parity.

At a simple pole $\zeta_\ell$ at either phase, define the stacked matrix
\begin{equation}
 V_\ell=-\frac{\operatorname{adj}M_\theta(\zeta_\ell)}
 {\zeta_\ell(\det M_\theta)'(\zeta_\ell)}
 \begin{pmatrix}G_{-2}(\zeta_\ell)\\G_2(\zeta_\ell)\end{pmatrix}.
 \label{eq:spec-residue}
\end{equation}
It follows from Eq.~\eqref{eq:spec-projector} that the two block rows of $V_\ell$ equal $E_\ell(-2,0)$ and $E_\ell(2,0)$. For $j\ne\pm2$,
\begin{equation}
 E_\ell(j,0)=\gamma_\theta(G_{j+2},G_{j-2})V_\ell ,
\end{equation}
with the Green matrices evaluated at $\zeta_\ell$. For $\theta=\pi$,
the derivative of the determinant required in Eq.~\eqref{eq:spec-residue}
follows from Eqs.~\eqref{eq:spec-det} and \eqref{eq:spec-P}.
Implicit differentiation of the characteristic equation
$qR^2+(1-\zeta^2)R-q=0$, with $q=\zeta h$, gives
\begin{equation}
 R'(\zeta)=\frac{2\zeta R-h(R^2-1)}{2qR+1-\zeta^2}.
\end{equation}
For $0.62\pi$ we evaluate the determinant and its derivative directly at the gap poles, using the general matrix in Eq.~\eqref{eq:spec-M}. Equivalently, since $\zeta=e^{i\varphi}$, $\zeta_\ell(\det M_\theta)'(\zeta_\ell)=-i\,d(\det M_\theta)/d\varphi$ at $\varphi=\varphi_\ell$. The localization and infinite-time regional-occupation operators on the initial coin space are
\begin{align}
 Q_b&=\sum_\ell E_\ell(0,0),\\
 Q_2&=\sum_\ell\sum_{j=-2}^2
 E_\ell(j,0)^\dagger E_\ell(j,0).
\end{align}
Their expectations give $p_b$ and $P_{2,\mathrm{Ces}}^\infty$, respectively. By the reflection--rotation symmetry, both operators have only identity and $\sigma_y$ components; the latter vanish at $\pi$ because of complex conjugation. At $0.62\pi$, evaluation of their Pauli components gives Eqs.~\eqref{eq:spec-other-pb} and \eqref{eq:spec-other-bound}.

The Haar weight of the eigenvalue is $w_\ell=\Tr[E_\ell(0,0)]/2$, and its contribution to the Haar-averaged asymptotic regional occupation is 
\begin{equation}
 q_\ell=\frac12\sum_{j=-2}^2
 \Tr[E_\ell(j,0)^\dagger E_\ell(j,0)] .
\end{equation}
The continuous part has zero long-time mean in any finite region, and contributions from distinct eigenvalues dephase in the Ces\`aro average. Table~\ref{tab:spec-poles} lists the upper-gap values at $\pi$; each has a conjugate partner with the same weights.

\begin{table}[t]
 \caption{Upper-gap poles of the resolvent and their contributions  to the Haar-averaged bound weight and infinite Ces\`aro regional occupation for $d=2$, $\theta=\pi$. The corresponding lower-gap poles have the same weights.}
 \label{tab:spec-poles}
 \centering
 \begin{tabular}{ccc}
 \toprule
 $\arg(\zeta_\ell)/\pi$ & $w_\ell$ & $q_\ell$\\
 \midrule
 0.386198699 & 0.019216772 & 0.013696805\\
 0.406873323 & 0.025757414 & 0.017605112\\
 0.593126677 & 0.025757414 & 0.017605112\\
 0.613801301 & 0.019216772 & 0.013696805\\
 \bottomrule
 \end{tabular}
\end{table}
Summation over both gaps gives the state-independent values of $p_b$ and $P_{2,\mathrm{Ces}}^\infty$ reported for $\theta=\pi$ in Sec.~\ref{sec:spectral-resolvent}. The coin-space operators associated with these two sums are Hermitian and invariant under conjugation by $J$ and complex conjugation, owing to the symmetries of the real global-phase walk. These invariances eliminate all Pauli components, so the corresponding weights are state independent.

\section{Exact evaluation of the asymptotic velocity moments}\label{app:spec-moments}

The scattering contribution to the velocity measure can be obtained directly from the outgoing Green matrix. For the positive-velocity branch with $0<k<\pi/2$, take the interior on-shell boundary $r=e^{ik}$, $x=\sqrt2\lambda_+(k)$. The homogeneous band projector is
\begin{equation}
 \mathcal P_+(k)=
 \frac{\begin{pmatrix}r^{-1}&r^{-1}\\r&-r\end{pmatrix}
       +2I/x}{x+2/x}.
 \label{eq:spec-bandproj}
\end{equation}
The outgoing amplitude is $\mathcal P_+(k)W_+(r,x)\ket{\psi_C}$. For example, this expression follows by projecting the telescopic identity
\begin{equation}
 U_{\HH}^{-t}U_G^t=I+\gamma_\theta\sum_{n=0}^{t-1}
 U_{\HH}^{-n}\Pi_2 U_G^n
\end{equation}
onto the homogeneous band and taking the Abel boundary value. In momentum space the sum becomes $e^{2ik}F_{-2}(\zeta)+e^{-2ik}F_2(\zeta)$, with $\zeta\to\lambda_+(k)^{-1}$ from the unit disk. The outgoing scattering limit on the absolutely continuous component is the corresponding wave-operator limit \cite{richard}; the bound component has no propagating weight. The remaining spectral mass is the atom in Eq.~\eqref{eq:spec-measure}.

Let $K_\theta(k)=W_+^\dagger\mathcal P_+W_+$. The two wave numbers $k$ and $-k$ have the same group velocity, while $k+\pi$ in the opposite band has the same weight by parity. Since $|dk/dv|=[(1-v^2)\sqrt{1-2v^2}]^{-1}$ for $0<v<h$, summing the two equal-velocity contributions and both bands yields $\rho_{\HH}(v)\bra{\psi_C}S_\theta(k(v))\ket{\psi_C}$, where $S_\theta(k)=K_\theta(k)+K_\theta(-k)$. The reflected density uses the transformed coin $J\ket{\psi_C}$. The change of variable $v=v_+(k)$ in the positive-velocity integral gives Eq.~\eqref{eq:spec-other-T}, including the sign $(-1)^n$ and the conjugation by $J$ for negative velocities. At $0.62\pi$, we evaluate these matrix integrals directly in $k$ by Gauss--Legendre quadrature, without imposing
complex-conjugation symmetry. In particular, $T_0+Q_b=I$, and the Pauli coefficients can be extracted as $a=\Tr(\sigma_x T_1)/2$, $b=\Tr(\sigma_z T_1)/2$, $C=\Tr(T_2)/2$, and $C_y=\Tr(\sigma_y T_2)/2$.

At $\theta=\pi$, complex conjugation further implies $K_\pi(-k)=K_\pi(k)^*$, so the positive-velocity density is $2\rho_{\HH}(v)\bra{\psi_C}\operatorname{Re}K_\pi(k)\ket{\psi_C}$, where $\operatorname{Re}$ denotes the entrywise real part. For the following closed evaluation, write $K=K_\pi$. Substituting Eqs.~\eqref{eq:spec-Wentries} and \eqref{eq:spec-Wpoly} and using
$\bar r=r^{-1}$, $\bar x=2/x$, and Eq.~\eqref{eq:spec-quadratic}, the matrix reduces to
\begin{align}
 \operatorname{Re}K&=A_v I+(\tau_v-F_v)\sigma_x+
                    (\tau_v+F_v)\sigma_z,\\
 A_v&=\frac{N(u)}{2D(u)},\qquad
 F_v=\frac{2u(8u^2-5)}{D(u)},\\
 \tau_v&=\frac{u^{3/2}}{2\sqrt{1+u}D(u)} ,
\end{align}
with $u=\cos^2k=v^2/(1-v^2)$ and $N(u)$ and $D(u)$ given by Eqs.~\eqref{eq:spec-N} and \eqref{eq:spec-ND}, respectively. In particular, $4D(u)=|P(e^{2ik})|^2$, which is strictly positive on $0\leq u\leq1$. Reflection combined with a coin rotation flips $r_x$ and $r_z$ for negative velocities, giving Eq.~\eqref{eq:spec-density}. No dependence on $r_y$ remains.

The moments can be expressed through two linear functionals,
\begin{align}
 \mathcal I[f]&=\frac1\pi\int_0^1
 \frac{f(u)}{\sqrt{u(1-u)}}\,du,\\
 \mathcal J[f]&=\int_0^1\frac{f(u)}{\sqrt{1-u^2}}\,du.
\end{align}
In fact, $2\rho_{\HH}(v)\,dv=du/[\pi\sqrt{u(1-u)}]$ on $0<v<h$. Separating the even and odd contributions in Eq.~\eqref{eq:spec-density} gives
\begin{align}
 p_{\rm pr}&=\mathcal I[N/D],\label{eq:spec-pr}\\
 C&=\mathcal I\left[\frac{uN}{(1+u)D}\right],\\
 a+b&=2\mathcal I\left[\frac{u^2}{(1+u)D}\right],\\
 b-a&=\frac8\pi\mathcal J
 \left[\frac{u(8u^2-5)}{D}\right],
 \label{eq:spec-integrals}
\end{align}
where $p_{\rm pr}=1-p_b$. These are integrals of proper rational functions against elementary weights. For simple poles $u_\ell$, write $f(u)=\sum_\ell c_\ell/(u-u_\ell)$. Then
\begin{align}
 \mathcal I[f]&=\sum_\ell c_\ell I_0(u_\ell),\\
 \mathcal J[f]&=\sum_\ell c_\ell J_0(u_\ell).
\end{align}
For a generic pole argument $u_\star$, the first kernel follows by $u=(1-\cos\phi)/2$:
\begin{equation}
 I_0(u_\star)=-\frac{1}{\sqrt{u_\star}\sqrt{u_\star-1}} .
\end{equation}
For the second, the substitutions $u=\sin\phi$ and $t=\tan(\phi/2)$ reduce the integral to a quadratic denominator, $\int_0^1 2\,dt/[2t-u_\star(1+t^2)]$. Factoring it yields
\begin{align}
 J_0(u_\star)&=-\frac{\log(1-1/t_+)-\log(1-1/t_-)}
                  {\sqrt{1-u_\star^2}},\\
 t_\pm&=\frac{1\pm\sqrt{1-u_\star^2}}{u_\star}.
\end{align}
The principal roots and logarithms give these kernels for the poles used here, with complex terms paired with their conjugates. For a rational function $n(u)/D(u)$, $c_\ell=n(u_\ell)/D'(u_\ell)$. If the denominator is $(1+u)D(u)$, the residues at the zeros of $D$ include an additional factor $(1+u_\ell)^{-1}$ and the extra pole at $u=-1$ contributes $n(-1)/D(-1)$. Thus all quantities in Eqs.~\eqref{eq:spec-pr}--\eqref{eq:spec-integrals} are specified by polynomial roots and elementary functions, without numerical quadrature. Evaluating the finite sums reproduces Eq.~\eqref{eq:spec-abc} and $p_{\rm pr}=0.8201032575753\ldots$. The bound-state residue weights and the propagating weight sum to unity in the high-precision evaluation.

Finally, for either phase the Haar average of the individual ratios is obtained by choosing the polar axis along $(\hat x+\hat z)/\sqrt2$. Set $p=(a+b)/\sqrt2$, $q_v=(a-b)/\sqrt2$ and let $w$ be the projection of the unit Bloch vector onto this axis. Averaging the squared drift over the azimuth gives $p^2w^2+q_v^2(1-w^2)/2$. Because the denominator depends only on $w^2$, and the azimuthal mean of $C_y r_y$ vanishes even at fixed $w$,
\begin{align}
 \ha{\eta_B^\infty}
 &=\int_0^1
 \frac{C-p^2w^2-q_v^2(1-w^2)/2}{c-2c^2w^2}\,dw
 \nonumber\\
 &=(C-q_v^2/2)L_0+(q_v^2/2-p^2)L_2,
 \label{eq:spec-haarclosed}\\
 L_0&=\frac{\operatorname{atanh}\sqrt{2c}}{c\sqrt{2c}},
 \qquad L_2=\frac{cL_0-1}{2c^2}.
\end{align}
This proves the closed evaluation in Eq.~\eqref{eq:spec-etainf} at $\pi$ and gives the same Haar averaging formula for the numerically evaluated coefficients at $0.62\pi$.

\section{Asymptotic expansion near the ballistic fronts}\label{app:spec-airy}

The continuum propagator at $j>2$ can be obtained from the inside--outside discontinuity of $F_j(\zeta)$ on the unit circle. Indeed, the coefficient of $\zeta^t$ in the resolvent is $U_G^t$ for $t\geq0$. The difference of its interior and exterior radial boundary values recovers the spectral measure, with the gap poles accounted for separately. At a noncritical band point, the homogeneous spatial contour residue is $e^{ikj}\mathcal P_\sigma(k)/v_\sigma(k)$, where $\mathcal P_\sigma$ is the corresponding band projector. The interior boundary selects the positive-velocity root for $j>2$, and the exterior boundary the negative-velocity root. The signed discontinuity followed by the change of variable $d\arg \zeta=v_\sigma(k)\,dk$ on each monotonic branch yields
\begin{align}
 \Psi_{\rm ac}(j,t)
 &=\sum_{\sigma=\pm}\int_{-\pi}^{\pi}\frac{dk}{2\pi}
 e^{ikj}\lambda_\sigma(k)^t\,\mathcal A_\sigma(k)
 \ket{\psi_C},\\
 \mathcal A_\sigma(k)
 &=\mathcal P_\sigma(k)
 W_+(e^{ik},\sqrt2\lambda_\sigma(k)).
 \label{eq:spec-continuum}
\end{align}
Here $\Psi_{\rm ac}$ denotes the absolutely continuous part of the state; the discrete part is $\sum_\ell\lambda_\ell^t E_\ell(j,0)\ket{\psi_C}$. It is exponentially small in $|j|$ near a ballistic front. The outgoing amplitudes are algebraic functions of the homogeneous dispersion, obtained from the finite-dimensional system in Eq.~\eqref{eq:spec-M}. At $\pi$, Eqs.~\eqref{eq:spec-Wentries} and \eqref{eq:spec-Wpoly}, together with the absence of unit-circle zeros of $P$, ensure their smoothness. At $0.62\pi$, the projected amplitudes are regular at the front stationary points. In the expansion, the projected propagating amplitude on each branch has at most removable poles at the band edges: the meromorphic dependence on the local momentum variable and the square-integrability of the scattering amplitudes exclude nonremovable poles on the physical branch. We use this expansion at fixed phase rather than uniformly in the distance of a gap pole from a band edge.

For $j=ht+\xi_t t^{1/3}$ with bounded $\xi_t$, the phase $j k-t\omega(k)$ of the first band near $k=0$ satisfies
\begin{equation}
 jk-t\omega(k)=\xi_t t^{1/3}k+
 \frac{t k^3}{12\sqrt2}+O(t k^5).
\end{equation}
Under $k=\kappa t^{-1/3}y$ this becomes $y^3/3+\kappa\xi_t y+O(t^{-2/3}y^5)$. The Airy function has the oscillatory integral representation
\begin{equation}
 \operatorname{Ai}(s)=\frac{1}{2\pi}
 \int_{\mathbb R}e^{i(y^3/3+sy)}\,dy .
\end{equation}
The leading term of the cubic stationary-phase expansion is therefore $\kappa t^{-1/3}\operatorname{Ai}(\kappa\xi_t)
\mathcal A_+(0)\ket{\psi_C}$. For the uniform expansion, one may use smooth cutoffs around the two stationary points and the local cubic coordinate proportional to $[3(hk-\omega(k))]^{1/3}$, with its real signed branch. The smooth amplitude has a well-defined value and first derivative at the stationary point. The usual uniform cubic stationary-phase estimate for bounded scaled displacements \cite{sunada} then gives an $O(t^{-2/3})$ amplitude remainder. Away from the two neighborhoods the phase derivative is bounded away from zero after division by $t$, and integration by parts gives $O(t^{-1})$ (piecewise on the momentum branches). The neighborhood of $k=\pi$ supplies a factor $(-1)^{t+j}$ relative to the first saddle since $U_{\HH}(k+\pi)=-U_{\HH}(k)$ and $W_+(-r,-x)=W_+(r,x)$, the latter being a consequence of parity for the two even defect positions (and explicit in Eqs.~\eqref{eq:spec-Wentries} and \eqref{eq:spec-Wpoly} at $\pi$). Combining the two saddles and the exponentially small discrete term gives, uniformly for bounded $\xi_t$,
\begin{align}
 \Psi(j,t)&=[1+(-1)^{t+j}]\kappa t^{-1/3}
 \operatorname{Ai}(\kappa\xi_t)\nonumber\\
 &\quad\times\mathcal P_+(0)W_+(1,\sqrt2)\ket{\psi_C}
 +O(t^{-2/3}).
 \label{eq:spec-airyamp}
\end{align}
The inaccessible parity sector is identically zero. At the saddle $r=1$, $x=\sqrt2$, the general matrix $M_\theta$ gives a closed expression for $W_+$. Writing $w=e^{i\theta}$, define the polynomials
\begin{align}
 f(w)&=w^2-(2+\sqrt2)w+3+2\sqrt2,\\
 g(w)&=(1+\sqrt2)(w-1)^2,\\
 \mathcal D(w)&=(w^2-w+1+\sqrt2/2)\nonumber\\
 &\quad\times[w^2-(2+\sqrt2)w+2+\sqrt2].
\end{align}
Direct substitution of the Green matrices of Appendix~\ref{app:spec-secular} into Eq.~\eqref{eq:spec-M} and then Eq.~\eqref{eq:spec-W} gives
\begin{equation}
 W_+(1,\sqrt2)=
 \frac{w}{2\mathcal D(w)}
 \begin{pmatrix}f(w)&-g(w)\\g(w)&f(w)\end{pmatrix}.
\end{equation}
This reduces to $I$ at $w=1$ and to Eq.~\eqref{eq:spec-Wfront} at $w=-1$. The homogeneous rank-one projector $\mathcal P_+(0)=(I+H)/2$ is real symmetric; hence only the identity component of $W_+ W_+^\dagger$ contributes to its trace. For $|w|=1$,
\begin{align}
 \Tr[\mathcal P_+(0)W_+W_+^\dagger]
 &=\frac{|f(w)|^2+|g(w)|^2}{4|\mathcal D(w)|^2}
 \nonumber\\
 &=\frac{1+4s_\theta^2}{1+8s_\theta^2(2s_\theta-1)^2}.
\end{align}
Here $s_\theta=1-\cos\theta$. The second equality follows by using $w+w^{-1}=2\cos\theta$. For accessible sites, Haar averaging the squared norm in Eq.~\eqref{eq:spec-airyamp} uses the linear input density $I/2$:
\begin{equation}
 \ha{\|\mathcal P_+(0)W_+\ket{\psi_C}\|^2}
 =\tfrac12\Tr[\mathcal P_+(0)W_+W_+^\dagger]
 =\tfrac12\mathcal A(\theta).
\end{equation}
Squaring the leading amplitude, with its parity factor of two, gives Eq.~\eqref{eq:spec-airy-general}. The amplitude remainder contributes $O(t^{-1})$ to the probability. At $\theta=\pi$, the trace is $1/17$, giving Eq.~\eqref{eq:spec-airy}. For the homogeneous walk, $W_+=I$ and the trace is one, giving the leading probability coefficient $2\kappa^2$. The left-front result follows by reflection and Haar invariance.

\end{document}